\documentclass[a4paper]{cas-sc}
\usepackage[numbers,sort&compress]{natbib}

\usepackage{pgfplots}
\pgfplotsset{compat=1.17}
\usepackage{glossaries}
\setacronymstyle{long-short}
\glsdisablehyper
\newcommand*{\ac}{\gls}
\usepackage{subcaption}
\usepackage{amsmath}
\usepackage{float} 

\usetikzlibrary{decorations.pathmorphing, patterns, arrows.meta, calc}
\definecolor{simblue}{HTML}{2A78D6}

\newacronym{DEM}{DEM}{discrete element method}
\newacronym{DNS}{DNS}{direct numerical simulation}
\newacronym{LES}{LES}{large eddy simulation}
\newacronym{GPU}{GPU}{graphics processing unit}
\newacronym{CPU}{CPU}{central processing unit}
\newacronym{FEM}{FEM}{finite element method}

\def\tsc#1{\csdef{#1}{\textsc{\lowercase{#1}}\xspace}}
\tsc{WGM}
\tsc{QE}

\begin{document}
\let\WriteBookmarks\relax
\def\floatpagepagefraction{1}
\def\textpagefraction{.001}

\shorttitle{Full-scale modeling of ballasted bridge tracks}

\shortauthors{K. Kulkarni et~al.}

\title [mode = title]{Full-scale modeling of ballasted bridge tracks under combined vibratory and thermal loading}  



%

\author[1]{Kajol Kulkarni}

\cormark[1]

\fnmark[1]

\ead{kajol.kulkarni@fau.de}

\ead[url]{}

\credit{Conceptualization, Methodology, Software, Validation, Formal analysis, Investigation, Data curation, Visualization, Writing -- original draft}

\affiliation[1]{organization={Chair for Scientific Computing, Friedrich-Alexander-Universität Erlangen-Nürnberg},
            addressline={Cauerstraße 11},
            city={Erlangen},
            postcode={91058},
            state={Bavaria},
            country={Germany}}

\author[2]{Samuel Kemmler}[orcid=0000-0002-9631-7349]

\fnmark[2]

\ead{}

\ead[url]{}

\credit{Conceptualization, Methodology, Supervision, Writing -- review \& editing}

\author[2]{Patrick Simon}[orcid=0000-0002-1538-177X]

\fnmark[3]

\ead{}

\ead[url]{}

\credit{Conceptualization, Resources, Supervision, Writing -- review \& editing}

\author[2]{Matthias Baeßler}[orcid=0000-0002-5182-7310]

\fnmark[3]

\ead{}

\ead[url]{}

\credit{Conceptualization, Supervision, Resources, Writing -- review \& editing}

\author[1]{Harald Köstler}[orcid=0000-0002-6992-2690]

\fnmark[3]

\ead{}

\ead[url]{}

\credit{Supervision, Resources, Funding acquisition, Writing -- review \& editing}
\affiliation[2]{organization={Bundesanstalt für Materialforschung und -prüfung (BAM)},
            addressline={Unter den Eichen 87},
            city={Berlin},
            postcode={12205},
            state={Berlin},
            country={Germany}}

\cortext[1]{Corresponding author}



\begin{abstract}
Ballasted railway tracks on bridges are at a risk of degradation through the combined action of bridge vibration and thermally
induced rail forces on the sleeper\--ballast interface. These mechanisms arise from the rearrangement of
individual ballast grains, which continuum models cannot resolve and discrete element method
studies have so far captured only at laboratory scale with a few sleepers. The present study introduces a numerical model
for the full-scale discrete element--multibody modeling of a ballasted bridge track, with the rails
represented as co-rotational beam chains, expanding the model up to 81 sleepers and about 1.3 million 
particles along the span. The developed methodology and model are shown to capture the lateral displacement 
behavior of the sleeper\--ballast system, and are then applied at bridge scale to study the sleeper 
response and the underlying granular behavior of the ballast bed under combined vibratory and thermally 
induced lateral loading.
\end{abstract}

\begin{graphicalabstract}
\includegraphics[width=\textwidth,height=0.75\textheight,keepaspectratio]{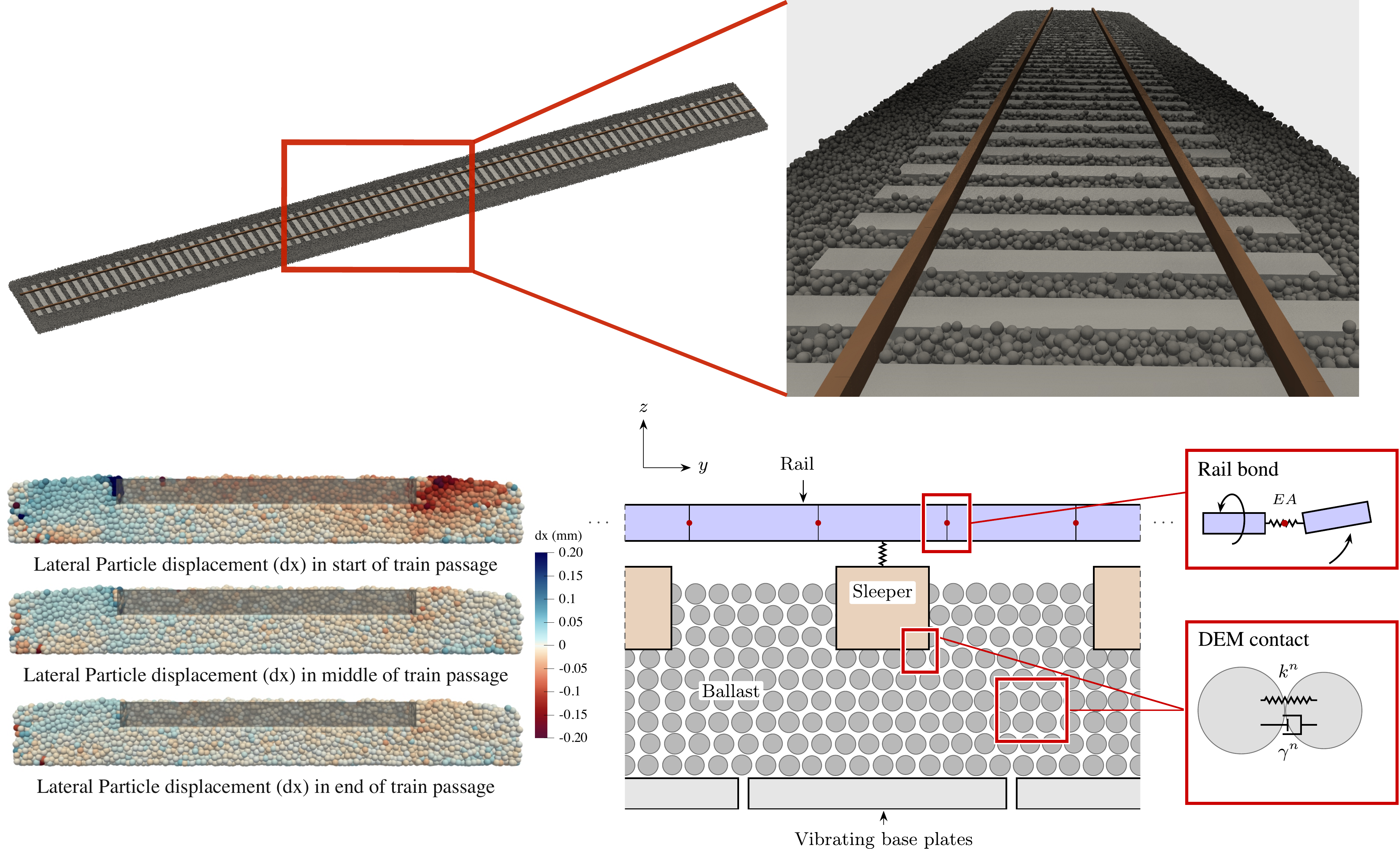}
\end{graphicalabstract}

\begin{highlights}
\item GPU-accelerated DEM--multibody model of a ballasted bridge track with 81 sleepers.
\item Rails modeled as co-rotational Euler--Bernoulli beam chains coupling all sleepers.
\item Vibration amplifies compression-driven sleeper displacement in transition zones.
\item Sleeper response is governed by ballast rearrangement, not rigid translation.
\end{highlights}


\maketitle
\glsresetall
\section{Introduction}
\label{sec:introduction}
Railway ballast systems play a critical role in maintaining the stability and alignment of the railway tracks. During their service life, railway tracks
are subjected to various loading conditions, such as repeated dynamic train loads \citep{kish1985influence}, high thermal stresses, and temperature fluctuations \citep{pucillo2016thermal,yang2016thermal}. These conditions can gradually 
lead to the degradation of the track \citep{kish2013track}. Among the different track environments, ballasted tracks on railway bridges are particularly susceptible to degradation, 
as they are additionally affected by bridge vibration. These effects ultimately influence the sleeper\--ballast interaction, which governs the
track's lateral resistance and deformation behavior.

A standard railway track comprises of several parts, including rails, fasteners, sleepers, and a granular ballast bed, also known as the track bed. 
The ballast bed is composed of densely packed, angular crushed stone. Track ballast carries both the rails’ static weight and the dynamic loads from passing trains, while also distributing loads, providing drainage, and restraining track movement.
The sleeper may be constructed from steel, iron, or reinforced concrete. A study on the development of modern railway track technologies can be found in \citet{riessberger2018some}. 
The paper highlights how rails, sleepers, and ballast interact to maintain track geometry. Sleepers transfer loads from the rails to the ballast, but limited contact between concrete 
sleepers and ballast can create high local stresses and damage.
Rails are made from different grades of steel, providing strength and resistance to wear.
They support and guide train wheels while transferring wheel loads to the sleepers and the underlying track structure. 
Notwithstanding its effectiveness, the ballast system is vulnerable to gradual deformation when subjected to repeated dynamic loading \citep{yoshitake1988manufacture,jablonska2023advanced}.

When the train travels across the railway bridge, it induces vibration in the track-bridge system. These vibrations can destabilize the tightly packed ballast 
particles, altering the forces between the ballast particles within the granular assembly. Over repeated loading cycles, this process can lead to progressive movement of the sleepers 
and ballast particles, which may ultimately cause buckling to the rail or track creep. Understanding the mechanisms that govern sleeper movement and buckling under vibratory loading 
is therefore important for improving track stability and long-term maintenance strategies. 

Track buckling results from the interaction between thermally induced axial forces in the rails 
and the lateral resistance of the track. In continuously welded rail, the rails 
are restrained from expanding longitudinally, so a rise in rail temperature induces a large axial 
compressive force in the rails \citep{kish2013track,pucillo2016thermal}. Since a real track is never 
perfectly straight, small lateral misalignments convert part of this axial force into a lateral force 
acting on the sleepers, which is resisted by the lateral resistance of the ballast bed \citep{yang2016thermal}. 
As long as this resistance is sufficient, the track remains stable. Under cyclic vibration, however, the 
contact forces between the ballast particles are periodically reduced, and with them the lateral 
resistance that can be mobilized at the sleeper\--ballast interface \citep{baessler2025ballasted}. The 
misaligned section can then deflect further, which in turn increases the lateral force, until the 
resistance is exceeded and the track buckles laterally. Bridge vibration therefore does not cause 
buckling by itself, but it reduces the thermal load that the track can sustain.
The present study reproduces this mechanism by combining an initial lateral rail misalignment, 
an axial compressive rail force, and vertical base vibration of the bridge.

The behavior of a ballasted track on a railway bridge is a complex multi-physics problem, which involves the dynamic interaction between the train, the track and
the bridge, the thermal loading of the rails, and the mechanical response of the granular ballast bed. Most of the numerical studies of such systems are
therefore based on continuum methods, such as the \ac{FEM}, in which the ballast is represented as a continuous medium or by simplified spring
and damper elements \citep{baessler2025ballasted,lim2008parametric}. For instance, \citet{baessler2025ballasted} used a finite element
model of a complete railway bridge to determine the track creep under different vibration acceleration amplitudes and its interaction with rising
temperatures and track buckling. Mathematical models describe the track as an Euler\--Bernoulli or Timoshenko beam in frictional contact with obstacles
or supported by elastic, frictional, or hypoplastic foundations \citep{andrews1996dynamic,dumont2015dynamic,heibig2022dynamic,bauer2025modeling}, and
multibody track models have been combined with machine-learning surrogates to assess the buckling risk efficiently \citep{agustin2025railway}.
These models are computationally efficient and can represent the complete track-bridge system. However,
the ballast resistance in these models is usually prescribed from experimental data or constitutive assumptions, and the movement of the individual ballast particles cannot be captured.

Because these mechanisms originate from the discrete interaction and rearrangement of individual ballast particles, continuum-based approaches may not fully 
resolve the underlying particle-scale behavior. This motivates the use of particle-based numerical methods, particularly the \ac{DEM}, for investigating 
sleeper\--ballast interaction. \ac{DEM} studies resolve the ballast particles explicitly and have provided insight into the
lateral resistance of single sleepers: the ballast friction and the sleeper base were identified as the main contributors to the
lateral resistance \citep{shi2024analysis}, textured sleeper bottoms increased the resistance by up to 32\% \citep{guo2020effect}, and
coupled \ac{DEM}--\ac{FEM} simulations showed that an decrease in ballast densityreduces both the lateral resistance and the buckling
temperature of continuously welded rail \citep{khatibi2021numerical}. On bridges, a coupled \ac{DEM}--multi-flexible-body model combined
with field tests showed stronger ballast vibration than on subgrade and a progressive stiffening of the ballast bed under repeated
train loading \citep{qian2026discrete}. Because of their high computational cost, however, such \ac{DEM} studies have been restricted
to laboratory-scale setups with one or a few sleepers or to short track sections, and none of them combines bridge vibration with
thermally induced rail forces.
Such reduced models cannot represent a bridge track. On a bridge, the sleepers are coupled through the 
rails, so that a local misalignment or a local loss of ballast support is redistributed over many 
neighboring sleepers by rail bending, and the lateral force induced by the compressed rails varies along 
the track. In addition, the vibration amplitude of the bridge deck varies along the span, so that 
neighboring sleepers and the ballast between them are excited differently. The resulting differential 
motion and rearrangement of the ballast bed cannot develop in a single-sleeper setup bounded by rigid walls, 
and capturing it requires the complete span, including all sleepers, the rails, and the shared ballast bed, 
to be resolved at the particle scale. In particular, this study addresses the following two research gaps:
\begin{enumerate}
 \item \textbf{A full-scale \ac{DEM} model of a ballasted bridge track.} 
The prediction of sleeper displacements along a full bridge span under combined vibratory and 
thermally induced lateral loading remains insufficiently explored, particularly using \ac{DEM} 
models in which ballast resistance emerges from particle interactions rather than being prescribed.

\item \textbf{Study of ballast behavior at bridge scale.} The grain-scale response of the ballast 
bed under combined loading remains incompletely understood at the scale of a full bridge. 
In particular, further investigation is needed to characterize particle translations and rotations, 
identify the particles most strongly mobilized, and establish how these mechanisms relate to sleeper displacements.
\end{enumerate}
\ac{DEM} is an established approach for studying railway ballast \citep{aela2025discrete,guo2020calibration}. 
Railway ballast is a discontinuous granular material whose macroscopic behavior is governed by 
particle-scale interactions, including contact forces, friction, interlocking, and rearrangement. 
\ac{DEM} resolves these interactions explicitly and follows the evolution of individual ballast particles 
under cyclic loading, which makes it well suited for investigating settlement, deformation, and sleeper
movement. Coupled with finite element, multibody, or fluid solvers, it has also been used to study ballast--structure and
train--track interaction \citep{aela2025discrete}. Its computational cost, however, increases with the number of particles and contacts. Since the
contact interactions are local, \ac{DEM} is well suited for massively parallel architectures such as 
\glspl{GPU} \citep{zhang2024chrono,ravedutti2025p4irs}, which makes full-scale track simulations feasible.

To represent thermally induced lateral loading in a full-scale track model, the rails must also be included, since they carry the axial compression
caused by temperature changes, resist lateral bending, and distribute a local disturbance over many sleepers. In many \ac{DEM} studies of
sleeper\--ballast interaction, such as single-sleeper push tests, the rails are not modeled, and the loads are 
applied directly to the sleeper \citep{guo2020effect,shi2024analysis,chalabii2022effect}. Since the rails are continuous steel
members, they cannot be represented appropriately by \ac{DEM} contacts. In this study, the rails are therefore modeled using a multibody approach,
in which each rail is discretized into a chain of rigid segments connected by co-rotational Euler\--Bernoulli beam elements. 
This study therefore aims to develop a full-scale \ac{DEM}--multibody model of ballasted railway track on a bridge and to investigate sleeper response and ballast behavior 
under combined vibratory and thermally induced lateral loading. The main contributions of this work are:
\begin{itemize}
\item A GPU-accelerated \ac{DEM} model of ballasted track, scaled to a full bridge span by increasing the number of modeled sleepers and extending the 
associated ballast bed.
\item A sleeper-by-sleeper assessment of lateral displacement along the bridge span, examining the 
contributions of the individual loading components and the extent of displacement amplification 
under combined loading.
\item A particle-scale analysis of ballast displacement and rotation throughout the ballast bed, 
examining their relationship with sleeper movement.
\end{itemize}




\section{Numerical modeling}
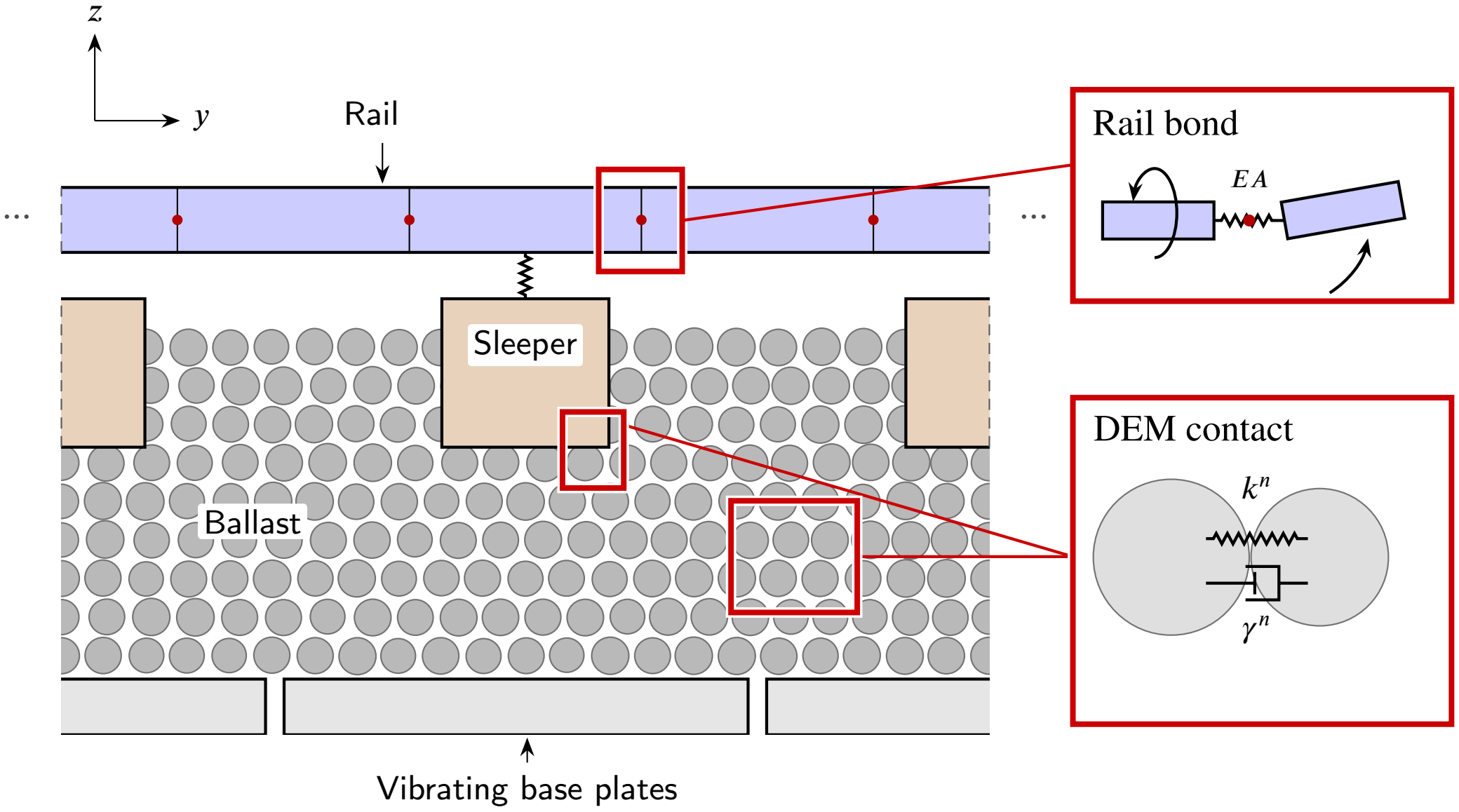
\begin{figure}
  \centering
\begin{tikzpicture}[
  x=1.75cm, y=1.75cm, >={Stealth[length=5pt]}, font=\small,
  padspring/.style={
    thick, decorate,
    decoration={zigzag, pre length=1pt, post length=1pt,
                segment length=2.6pt, amplitude=1.4pt}
  },
  cut face/.style={densely dashed, thin, black!65},
  spy frame/.style={
    draw=red!80!black, line width=1.5pt,
    preaction={draw=white, line width=2.8pt}
  },
  part label/.style={fill=white, rounded corners=1pt, inner sep=1.5pt}
]

\begin{scope}[shift={(0.18,3.31)}]
  \draw[->] (0,0) -- (0.46,0) node[right] {$y$};
  \draw[->] (0,0) -- (0,0.47) node[above] {$z$};
\end{scope}

\def\viewWidth{5}
\def\sleeperHalfWidth{0.45}
\def\sleeperCenter{2.5}
\def\drawBallastParticles{%
  \pgfmathsetseed{20261113}
  \foreach \row in {0,...,8} {
    \pgfmathsetmacro{\edgeZ}{0.426+0.208*\row}
    \foreach \edgeX in {0,\viewWidth} {
      \pgfmathsetmacro{\radius}{0.092+0.009*rnd}
      \draw[black!55, fill=gray!55] (\edgeX,\edgeZ) circle (\radius);
    }
    \foreach \col in {1,...,21} {
      \pgfmathsetmacro{\particleX}{
        \viewWidth*\col/22+0.10*mod(\row,2)*sin(180*\col/22)
        +0.012*(rnd-0.5)}
      \pgfmathsetmacro{\particleZ}{\edgeZ+0.006*(rnd-0.5)}
      \pgfmathsetmacro{\radius}{0.092+0.009*rnd}
      \draw[black!55, fill=gray!55]
        (\particleX,\particleZ) circle (\radius);
    }
  }
}

\begin{scope}
  \clip (0,0) rectangle (\viewWidth,3.05);

  \foreach \plateLeft/\plateRight in {-1.4/1.1,1.2/3.7,3.8/6.3} {
    \draw[fill=black!10, thick] (\plateLeft,0) rectangle (\plateRight,0.3);
  }

  \begin{scope}
    \clip (0,0.32) rectangle (\viewWidth,2.2);
    \drawBallastParticles
  \end{scope}

  \foreach \center in {0,\sleeperCenter,\viewWidth} {
    \draw[fill=brown!35, thick]
      ({\center-\sleeperHalfWidth},1.55)
      rectangle ({\center+\sleeperHalfWidth},2.35);
  }
  \draw[padspring] (\sleeperCenter,2.35) -- (\sleeperCenter,2.6);

  \draw[fill=blue!20, thick] (-0.625,2.6) rectangle (5.625,2.95);
  \foreach \joint in {0.625,1.875,3.125,4.375} {
    \draw[thin] (\joint,2.6) -- (\joint,2.95);
    \fill[red!70!black] (\joint,2.775) circle (1.4pt);
  }
\end{scope}

\foreach \edge in {0,\viewWidth} {
  \draw[cut face] (\edge,1.55) -- (\edge,2.35);
  \draw[cut face] (\edge,2.6) -- (\edge,2.95);
}
\node[text=black!70, inner sep=0pt] at (-0.24,2.775) {$\cdots$};
\node[text=black!70, inner sep=0pt] at (5.24,2.775) {$\cdots$};

\node[anchor=south] at (1.67,3.22) {Rail};
\draw[->, thin] (1.73,3.19) -- (1.73,2.97);
\node[part label] at (\sleeperCenter,2.10) {Sleeper};
\node[part label] at (1.03,1.15) {Ballast};
\node[anchor=north] (plates) at (2.51,-0.15) {Vibrating base plates};
\draw[->, thin] (plates.north) -- (2.51,-0.015);

\def\ballastSpyRegion{(3.608,0.659) rectangle (4.288,1.261)}
\def\sleeperSpyRegion{(2.70,1.33) rectangle (3.03,1.74)}
\draw[red!80!black, thick] (4.288,0.960) -- (5.45,0.960);
\draw[red!80!black, thick, preaction={ line width=2pt}]
  (3.03,1.67) -- (5.45,0.96);
\draw[spy frame] \ballastSpyRegion;
\draw[spy frame] \sleeperSpyRegion;

\begin{scope}[
  shift={(5.45,0.057)},
  contact spring/.style={
    thick, decorate,
    decoration={zigzag, pre length=2pt, post length=2pt,
                segment length=3pt, amplitude=1.4pt}
  }
]


 
  \draw[black!55, fill=gray!25] (0.53,0.90) circle (0.42);
  \draw[black!55, fill=gray!25] (1.33,0.90) circle (0.37);

  \draw[contact spring] (0.717,1.0) -- (1.266,1.0);
  \draw[thick] (0.717,0.76) -- (0.98,0.76)
               (0.98,0.70) -- (0.98,0.82);
  \draw[thick] (0.93,0.67) -- (1.11,0.67) -- (1.11,0.85) -- (0.93,0.85)
               (1.11,0.76) -- (1.266,0.76);
  \node[anchor=south] at (0.99,1.15) {$k^n$};
  \node[anchor=north] at (0.99,0.65) {$\gamma^n$};

\draw[spy frame] (0,2.28) rectangle (2.04,3.42);
\draw[spy frame] (0,0) rectangle (2.04,1.76);

  \draw[spy frame] (-2.105,2.440) rectangle (-2.555,2.990);
  \draw[red!80!black, thick] (-2.105,2.715) -- (0,3.015);

\draw[fill=blue!20, thick] (0.16,2.615) rectangle (0.76,2.815);
\begin{scope}[rotate around={10:(1.14,2.715)}]
  \draw[fill=blue!20, thick] (1.14,2.615) rectangle (1.78,2.815);
\end{scope}

\draw[contact spring] (0.76,2.715) -- (1.14,2.715);
\node[anchor=south, font=\scriptsize] at (0.95,2.83) {$EA$};
\fill[red!70!black] (0.95,2.715) circle (1.6pt);

\draw[->, thick] (1.14,2.715) ++(-58:0.46)
  arc[start angle=-58, end angle=-12, radius=0.46];
  \draw[->, thick] (0.44, 2.515) arc[start angle=-90, end angle=165, x radius=0.12, y radius=0.24];

\end{scope}
\node[
  fill=white,
  font=\fontfamily{ptm}\selectfont\scriptsize\normalsize,
  inner sep=3pt
] at (5.95,3.3) {Rail bond};

\node[
  fill=white,
  font=\fontfamily{ptm}\selectfont\scriptsize\normalsize,  
  inner sep=3pt
] at (6.1,1.65) {DEM contact};
\end{tikzpicture}
  \caption{Schematic representation of the numerical model coupling \ac{DEM} ballast with multibody track structure.}
  \label{fig:model_schematic}
\end{figure}
The numerical model (Figure~\ref{fig:model_schematic}) couples a \ac{DEM} representation of the ballast with a multibody representation of the
track structure. The ballast is represented by spherical particles, the sleepers by rigid boxes, and each rail
by a chain of rigid box segments. 
Particle--particle and particle--sleeper interactions are resolved by \ac{DEM} contacts
(Section~\ref{sec:dem}), neighboring rail segments are connected by co-rotational beam bonds
(Section~\ref{sec:rail_rail_interaction}), and the rails are attached to the sleepers by visco-elastic rail
pads (Section~\ref{sec:rail-sleeper interaction}). All bodies are advanced by the same semi-implicit time
integration scheme.

The \ac{DEM} \citep{cundall1979discrete} was employed to perform the simulations, as it is an established method for modeling
granular materials \citep{zhu2007discrete}. The simulations are carried out with P4IRS \citep{ravedutti2025p4irs}, which generates
performance-portable particle simulation code for \glspl{CPU} and \glspl{GPU} and has been shown to scale to millions of particles
on several supercomputers \citep{kulkarni2026performance}. In this study, spherical particles
were used to represent the ballast. A standard DEM simulation involves several key computational steps. 
First, the system is initialized by assigning particle positions, velocities, and material properties. 
Next, the forces acting on each particle are computed, including contact forces arising from particle–particle 
interactions and body forces such as gravity. The equations of motion are then integrated over time using an 
semi-implicit time-stepping scheme, which updates particle positions and velocities at each time increment. 


\subsection{Particle interaction and contact detection}
\label{sec:dem}
The contact force model applied in this study is the linear spring-dashpot model \citep{cundall1979discrete, luding2008introduction}.
The total force $\vec{F}_{p, i}$ and torque $\vec{T}_{p, i}$ on a particle are obtained by summing the contributions from all the contact forces, given by:
\begin{equation}
\begin{aligned}
\vec{F}_{p,i} &= \vec{F}_{p,i}^{c} + \vec{F}_{p,i}^{ext}, \\
\vec{T}_{p,i} &= \vec{T}_{p,i}^{c},
\end{aligned}
\end{equation}
where the contact force $\vec{F}_{p,i}^{c}$ is composed of a normal component and a tangential component, and
$\vec{F}_{p,i}^{ext}$ is the external force acting on each particle.
The normal contact force is determined by the particles’ stiffness and viscous dissipation as:
\begin{equation}
    \vec{F}_{n, i,j}^{c} = k^n \delta_{ij}^{n} \hat{n}_{ij} - \gamma^n \vec{v}_{ij}^{n},
\label{eq:normal_force_eqn}
\end{equation}
where $k^n$ is the normal stiffness coefficient, $\delta_{ij}^{n}$ is the normal overlap between particles
 $i$ and $j$, $\hat{n}_{ij}$ is the unit vector along the line connecting the centers of the particles,
 $\gamma^n$ is the normal damping coefficient, and $\vec{v}_{ij}^{n}$ is the relative normal velocity between the particles.

Similarly, the tangential contact force between particles is defined as:
\begin{equation}
\vec{F}_{t, i,j}^{c} = -k^t \delta_{ij}^{t} \hat{t}_{ij} - \gamma^t \vec{v}_{ij}^{t},
\end{equation}
where $k^t$ is the tangential stiffness coefficient, $\gamma^t$ is the tangential damping coefficient, 
and $\vec{v}_{ij}^{t}$ is the relative tangential velocity between the particles. $\delta_{ij}^{t}$ is the tangential displacement between 
particles $i$ and $j$,  $\hat{t}_{ij}$ is the unit vector along the tangential direction at the contact point. 
For the tangential force at the contact point, the model uses a history-dependent tangential spring displacement vector
that tracks the total tangential relative motion between particles over the duration of the contact. The $\delta_{ij}^{t}$ is initially set 
to zero when contact first occurs between particles ${i}$ and ${j}$.
As the particles remain in contact over subsequent timesteps, this tangential displacement is continuously updated.
The tangential force during the sticking phase is then determined using a tangential stiffness 
coefficient, $k^t$, as expressed below:
\begin{equation}
    \hat{F}_{ij}^{t} = -\min(k^{t} \delta_{ij}^{t}, \mu\|\hat{F}_{ij}^{n}\|)\frac{\hat{u}_{ij}^{t}}{\|\hat{u}_{ij}^{t}\|}.
\end{equation}

When the tangential force exceeds the static friction limit, the model smoothly switches to the dynamic friction regime, 
and the tangential spring displacement is rescaled to avoid non-physical buildup. This history-based approach captures 
realistic stick–slip and sliding friction behavior.

The normal stiffness and damping coefficients are calculated as:
\begin{equation}
    k^n = m_{\mathrm{eff}}\frac{\pi^2 + \left(\ln e_{\mathrm{dry}}\right)^2}{t_c^2},
\end{equation}
\begin{equation}
\gamma_n = -\frac{2 m_{\mathrm{eff}} \ln e_{\mathrm{dry}}}{t_c}.
\end{equation}

The $t_c$ represents the collision time between two particles, $ln e_{\mathrm{dry}}$ is the natural logarithm of the dry coefficient of restitution and the 
$m_{\mathrm{eff}}$ is the effective mass of the two colliding particles, which is defined as:
\begin{equation}
m_{\mathrm{eff}} =
\begin{cases}
\dfrac{m_i m_j}{m_i + m_j},
& \text{sphere--sphere contact}, \\[8pt]
m_i,
& \text{sphere--wall contact}, \\[4pt]
m_i,
& \text{sphere--box contact}.
\end{cases}
\end{equation}

The tangential stiffness and damping coefficients are calculated as:
\begin{equation}
k_t = \kappa k_n,
\end{equation}
\begin{equation}
\gamma_t = \sqrt{\kappa}\,\gamma_n,
\end{equation}
with $\kappa$ defined as:
\begin{equation}
\kappa = \frac{2(1-\nu)}{2-\nu}.
\end{equation}

With this, the total contact force and torque acting on particle $i$ can be expressed as:
\begin{equation}
\mathbf{F}_i = \sum_{j, j \neq i} (\mathbf{F}_{ij}^n + \mathbf{F}_{ij}^t),
\end{equation}
\begin{equation}
\mathbf{T}_i = \sum_{j, j \neq i} ((\mathbf{x}_{ij}^{c} -  \mathbf{x}_i) \times \mathbf{F}_{ij}^t).
\end{equation}

\subsubsection{Rolling resistance model}
In practice, ballast consists of irregularly shaped particles, which exhibit complex interactions due to their geometry. Explicitly modeling these
 shapes, however, can be computationally expensive, particularly for contact detection and force calculations \citep{boon2012new}. To achieve a balance between realism 
 and computational efficiency, spherical particles are employed to represent ballast. Simple particle shapes have been shown to reproduce
 the packing behavior of ballast \citep{suhr2020simple}, and when a rolling resistance model is
 applied to account for particle torque, spheres can effectively replicate the mechanical behavior of irregular ballast, including resistance to
 rotation and energy dissipation during particle interactions \citep{irazabal2017numerical,guo2020discrete}. The calibrated parameters, however,
 may not be transferable between different test configurations \citep{guo2020discrete}, so the model is calibrated against the experiment in
 Section~\ref{sec:dem_validation}. This approach allows the simulation to capture essential dynamics of real ballast while
 significantly reducing computational cost. 

In this study, Model C, as proposed by \citet{ai2011assessment}, was adopted because it accounts for the time-dependent rolling displacement of particles. Similar to the tangential-force 
calculation, the rolling displacement in Model C is initialized to zero at first contact and then updated at each subsequent timestep while the 
particles remain in contact. The rolling torque is computed from this updated displacement, enabling the model to capture the gradual development 
of rotational resistance and to represent energy dissipation during particle rolling more accurately. By incorporating this model, the simulation 
can reproduce both simplified and more realistic rotational-resistance effects in ballast particles.

The rolling resistance is modeled using a spring-dashpot formulation based on the relative angular motion of the contacting 
particles. For each contact, the effective contact radius, $R_{\mathrm{eff}}$, is defined as:
\begin{equation}
R_{\mathrm{eff}}=
\begin{cases}
\dfrac{R_i R_j}{R_i+R_j}, & \text{sphere--sphere contact},\\[8pt]
R_i, & \text{sphere--wall or sphere--box contact}.
\end{cases}
\end{equation}
The maximum admissible rolling-resistance torque is then defined as:
\begin{equation}
T_{\mathrm{roll}}^{\max}=\mu_r R_{\mathrm{eff}}\lVert\vec{F}_n\rVert,
\end{equation}
where ($\mu_r$) is the rolling-friction coefficient and 
($\vec{F}_n$) is the normal contact force.

The rolling deformation is evaluated from the relative angular velocity, ($\vec{\omega}_{ij}=\vec{\omega}_i-\vec{\omega}_j$), 
and is accumulated over time as a history-dependent rolling spring displacement. At each time step, the rolling spring 
displacement is incremented by ($\Delta t,\vec{\omega}_{ij}$). To prevent the elastic rolling contribution from exceeding the 
prescribed rolling-resistance limit, the magnitude of the accumulated displacement is restricted according to the maximum 
allowable torque and the rolling stiffness, ($k_r$).

The rolling torque consists of an elastic spring contribution and a viscous damping contribution. The elastic component is 
proportional to the accumulated rolling displacement, while the damping component is proportional to the relative angular 
velocity. Accordingly, the trial rolling torque is obtained as:
\begin{equation}
\vec{T}_r^{,*}=-k_r\vec{\xi}_r-\gamma_r\vec{\omega}_{ij},
\end{equation}
where ($\vec{\xi}_r$) is the limited rolling spring displacement and ($\gamma_r$) is the rolling damping coefficient. 

The rolling stiffness and the rolling damping coefficient are defined as:
\begin{equation}
k_r = \kappa_r R_{\mathrm{eff}}^{2} k_n,
\end{equation}
\begin{equation}
\gamma_r = 2 \zeta_r \sqrt{k_r I_{\mathrm{eff}}}.
\end{equation}

Finally, the magnitude of the resulting rolling torque is constrained by ($T_{\mathrm{roll}}^{\max}$). If the trial torque exceeds this limit, it is rescaled while 
retaining its direction. The resulting torque is then applied to the contacting particles as the rolling-resistance contribution.


\subsection{Multibody dynamics}
\label{sec:beam-theory}
In the present ballast--sleeper simulation, each rail line is modeled as a chain of rigid
segments that together form a multibody system. The ballast is still resolved by \ac{DEM} contacts, but neighboring rail segments do not interact through box--box DEM contact. Instead, they are connected by beam-type force elements.
This allows the rail to carry axial compression, lateral/vertical bending and torsion, while still
interacting with sleepers and ballast through the same time integration scheme.

\subsubsection{Rail--rail interaction: co-rotational beam bonds}
\label{sec:rail_rail_interaction}

A bond between two adjacent rail segments $a$ and $b$ is a co-rotational Euler--Bernoulli beam
element. It acts between the segment centers $\mathbf x_a$ and $\mathbf x_b$ and returns equal and
opposite forces plus consistent end moments. The element therefore transfers load along the rail
chain and can be interpreted as:
\begin{itemize}
  \item axial extension/compression from change of center distance,
  \item bending from segment-end rotations relative to the current centerline,
  \item torsion from relative twist of cross-sections,
  \item viscous damping in axial, transverse and rotational modes.
\end{itemize}

When the bond is formed, a reference store is created:
\begin{equation}
  \mathbf d_0 = \mathbf x_b^0-\mathbf x_a^0, \qquad
  L_0=\|\mathbf d_0\|, \qquad
  \mathbf n_0=\frac{\mathbf d_0}{L_0}.
\end{equation}
Here $\mathbf d_0$ is the reference chord (line joining segment centers), $L_0$ its length,
and $\mathbf n_0$ its unit direction.  
A reference lateral direction $\mathbf p_0$ is built from global $x$ and orthogonalized to $\mathbf n_0$:
\begin{equation}
  \mathbf p_0
  = \frac{\mathbf e_x-(\mathbf e_x\!\cdot\!\mathbf n_0)\mathbf n_0}
         {\left\|\mathbf e_x-(\mathbf e_x\!\cdot\!\mathbf n_0)\mathbf n_0\right\|}.
\end{equation}
The vector $\mathbf n_0$ points along the rail, and $\mathbf p_0$ points in the lateral direction of the rail. The positions of the
segment centers alone are sufficient to compute the axial deformation of the bond, but they do not contain any information on how
much each segment has rotated, which is required to compute bending and torsion. Therefore, $\mathbf n_0$ and $\mathbf p_0$ are
attached to both segments of the bond. For this purpose, they are transformed from the global frame into the local body frame of
each segment at the time of bond creation:
\begin{equation}
  \hat{\mathbf t}_i = \mathbf R_i^{\mathsf T}\mathbf n_0, \qquad
  \hat{\mathbf p}_i = \mathbf R_i^{\mathsf T}\mathbf p_0, \qquad i\in\{a,b\},
\end{equation}
where $\mathbf R_i$ is the rotation matrix of body $i$. Since $\hat{\mathbf t}_i$ and $\hat{\mathbf p}_i$ are fixed in the body
frame, they rotate together with the segment during the simulation. At any later time, their current directions in the global frame
are obtained as:
\begin{equation}
  \mathbf t_i=\mathbf R_i\hat{\mathbf t}_i, \qquad
  \mathbf p_i=\mathbf R_i\hat{\mathbf p}_i, \qquad i\in\{a,b\}.
\end{equation}
If the bond is undeformed, $\mathbf t_a$ and $\mathbf t_b$ remain aligned with the line joining the two segment centers, and
$\mathbf p_a$ and $\mathbf p_b$ remain parallel to each other. A deviation of $\mathbf t_i$ from this line indicates bending of the
bond, whereas a relative rotation of $\mathbf p_a$ and $\mathbf p_b$ about the rail axis indicates torsion. If both segments move
or rotate together as a rigid body, these vectors keep their relative orientation, and no deformation is measured.

Let $\mathbf d = \mathbf x_b-\mathbf x_a$ and $L=\lVert\mathbf d\rVert$. At time $t$, the local frame follows
the current chord:
\begin{equation}
  \mathbf e_1=\frac{\mathbf d}{L},\qquad
  \mathbf e_2 = \frac{\mathbf P_\perp(\mathbf p_a+\mathbf p_b)}
                     {\lVert\mathbf P_\perp(\mathbf p_a+\mathbf p_b)\rVert}, \qquad
  \mathbf e_3=\mathbf e_1\times\mathbf e_2,
\end{equation}
where
\begin{equation}
  \qquad \mathbf P_\perp = \mathbf I-\mathbf e_1\mathbf e_1^{\mathsf T},
\end{equation}
with $\mathbf e_2$ obtained from the average lateral direction of both segments, projected
orthogonally to $\mathbf e_1$.  
This is the key co-rotational step. In this process, the rigid-body motion of the whole element is filtered out, so
constitutive relations are applied only to local deformation.

For a rectangular rail section, the geometric constants are the area $A$, the second moments of
area $I_2$ and $I_3$ about the local section axes, and the Saint-Venant torsion constant $J$.
The beam rigidities are defined as $EA$, $EI_2$, $EI_3$, and $GJ$, where $E$ is the Young's modulus and $G$ is the shear modulus.
In the co-rotational formulation, these rigidities
are evaluated in the current local frame of the segment pair, so rigid-body motion of the whole
rail element does not generate spurious strain. The bond force update therefore captures
only true local deformation, such as:

\textbf{Axial force} acting along the rail axis is given as:
\begin{equation}
  N=\frac{EA}{L_0}(L-L_0).
\end{equation}

\textbf{Bending:} 
The end rotations of the two segments relative to the chord are
$\boldsymbol\varphi_i=\mathbf e_1\times\mathbf t_i$, with components
$\varphi_{i,k}=\boldsymbol\varphi_i\cdot\mathbf e_k$ ($k=2,3$). The end moments follow from the
stiffness matrix of an Euler--Bernoulli beam element:
\begin{align}
  \mathbf M_a &= -\sum_{k=2,3}\frac{EI_k}{L_0}\left(4\varphi_{a,k}+2\varphi_{b,k}\right)\mathbf e_k, \\
  \mathbf M_b &= -\sum_{k=2,3}\frac{EI_k}{L_0}\left(2\varphi_{a,k}+4\varphi_{b,k}\right)\mathbf e_k .
\end{align}
$EI_2$ governs vertical bending (about the lateral axis $\mathbf e_2$). $EI_3$ governs lateral
bending (about $\mathbf e_3$), which is the mode that resists the growth of the misalignment.

\textbf{Shear:} 
The transverse shear force is not an independent spring. It follows from the moment equilibrium
of the element, $\mathbf d\times\mathbf F^{sh}_a=\mathbf M_a+\mathbf M_b$:
\begin{equation}
  \mathbf F^{sh}_a = \frac{(\mathbf M_a+\mathbf M_b)\times\mathbf d}{L^2}.
  \label{eq:shear_force}
\end{equation}
For a pure transverse offset $\Delta$ between two clamped ends, this gives the classical result
$|\mathbf F^{sh}|=12EI\Delta/L_0^3$.

\textbf{Torsion:} twist angle $\psi$ is obtained from the relative orientation of the two
cross-sections around $\mathbf e_1$, giving the torsional moment:
\begin{equation}
  \mathbf M^{tor}=\frac{GJ}{L_0}\psi\,\mathbf e_1,
\end{equation}
applied with opposite sign to the two segment ends.

Viscous terms are added in axial, transverse and rotational modes. The transverse damping uses
\emph{deformational} relative velocity (rigid rotation removed), improving physical behavior under
large rigid-body motion.

The total force on segment $a$ is:
\begin{equation}
  \mathbf F_a
  = N\mathbf e_1+\mathbf F_a^{sh}+\mathbf F_a^{d,ax}+\mathbf F_a^{d,sh},
  \qquad
  \mathbf F_b=-\mathbf F_a,
\label{eq:bond_force}
\end{equation}
where $\mathbf F_a^{sh}$ is the transverse shear force shown in \eqref{eq:shear_force},
$\mathbf F_a^{d,ax}$ is the axial damping force given as:
\begin{equation}
  \mathbf F_a^{d,ax} = c_\mathrm{ax}\left[(\mathbf v_b-\mathbf v_a)\cdot\mathbf e_1\right]\mathbf e_1,
\end{equation}
and $\mathbf F_a^{d,sh}$ is the transverse damping force given as:
\begin{equation}
  \mathbf F_a^{d,sh} = c_\mathrm{sh}\,\mathbf P_\perp\mathbf v_\mathrm{def}.
\end{equation}

The torque on segment $a$ combines bending, torsion, rotational damping, and the moment of transverse damping about the bond midpoint:
\begin{equation}
  \boldsymbol\tau_a = \mathbf M_a+\mathbf M^{tor}_a+\boldsymbol\tau^{d,rot}_a+\tfrac12\mathbf d\times\mathbf F_a^{d,sh},
\label{eq:bond_torque}
\end{equation}
with opposite sign applied to segment $b$. The deformational relative velocity $\mathbf v_\mathrm{def}$ and the
rotational damping torque $\boldsymbol\tau^{d,rot}_a$ are given by:
\begin{align}
  \mathbf v_\mathrm{def} &= (\mathbf v_b-\mathbf v_a)-\tfrac12(\boldsymbol\omega_a+\boldsymbol\omega_b)\times\mathbf d,\\
  \boldsymbol\tau^{d,rot}_a &= c_\mathrm{rot}\,(\boldsymbol\omega_b-\boldsymbol\omega_a),
\end{align}
where $\mathbf v_a,\mathbf v_b$ and $\boldsymbol\omega_a,\boldsymbol\omega_b$ are the translational
and angular velocities of segments $a$ and $b$, and $c_\mathrm{rot}$ is the rotational damping coefficient.

This rail--rail bond model is the mechanism by which a local misalignment or local ballast support
loss spreads along the rail line. The rail stiffness redistributes load to neighboring sleepers,
while sleeper motion is resisted by ballast DEM contacts. Hence, the observed track response
emerges from the coupled action of
(i) multibody rail bending/torsion and
(ii) granular ballast resistance,
rather than from an imposed empirical rail spring.

The rail is idealized as a solid rectangular steel section of width $b$ (lateral) and height
$h$ (vertical), with $E=210$~GPa, $\nu=0.3$ and $G=E/[2(1+\nu)]$:
\begin{equation}
  A=bh,\qquad I_2=\frac{bh^3}{12},\qquad I_3=\frac{hb^3}{12},\qquad
  J=\alpha\beta^3\left[\frac13-0.21\frac{\beta}{\alpha}\left(1-\frac{(\beta/\alpha)^4}{12}\right)\right],
\end{equation}
with $\alpha=\max(b,h)$ and $\beta=\min(b,h)$. The damping coefficients are set as a fraction
$\zeta=0.1$ of the critical damping of the corresponding element mode. This uses the reduced mass
$m_\mathrm{eff}=m_am_b/(m_a+m_b)$ and the bending inertia of a segment,
$I_\mathrm{bend}=m(\ell^2+h^2)/12$:
\begin{equation}
  c_\mathrm{ax}=2\zeta\sqrt{\frac{EA}{L_0}\,m_\mathrm{eff}},\qquad
  c_\mathrm{sh}=2\zeta\sqrt{\frac{12\,EI_\mathrm{max}}{L_0^3}\,m_\mathrm{eff}},\qquad
  c_\mathrm{rot}=2\zeta\sqrt{\frac{4\,EI_\mathrm{max}}{L_0}\,\frac{I_\mathrm{bend}}{2}},
\end{equation}
where $EI_\mathrm{max}=\max(EI_2,EI_3)$.

\subsubsection{Rail--sleeper interaction}
\label{sec:rail-sleeper interaction}

Each on-sleeper segment is connected to the sleeper beneath it through a viscoelastic rail pad.  
The pad force depends on (i) the deviation of the relative displacement from its initial offset
\[
\mathbf r_0 = (\mathbf x_r - \mathbf x_s)\big|_{t=0},
\]
and (ii) the relative rotation \(\boldsymbol\theta\), defined as the rotation vector associated with
\(\mathbf R_r \mathbf R_s^{\mathsf T}\):
\begin{align}
  \mathbf F_r &= -\mathbf K_p\!\left[(\mathbf x_r-\mathbf x_s)-\mathbf r_0\right]
                 -\mathbf C_p\,(\mathbf v_r-\mathbf v_s), &
\mathbf F_s &= -\mathbf F_r, &
  \boldsymbol\tau_r &= -k_\theta\,\boldsymbol\theta - c_\theta\,(\boldsymbol\omega_r-\boldsymbol\omega_s),
\end{align}
with $\mathbf K_p=\operatorname{diag}(k_\mathrm{lat},k_\mathrm{lat},k_\mathrm{vert})$ and
$\mathbf C_p=\operatorname{diag}(c_\mathrm{lat},c_\mathrm{lat},c_\mathrm{vert})$. 
Gap between the rail segments have no pad. They are carried only by the beam bonds to their neighbors. The rotational pad
stiffness stops an on-sleeper segment from pivoting freely about the fastening point under the
moment applied by its cantilevered neighbors. The sleepers are kept from rotating in the
simulation, so the pad's reaction torque on the sleeper is not applied.



The lateral resistance of the track therefore emerges from the combined response of rail
bending stiffness, fastening stiffness and the granular ballast. It is not prescribed through an
empirical ballast spring. The resulting sleeper forces and displacements are recorded at the end
of each loading cycle and evaluated in Section~\ref{sec:results}.

\subsection{Modeling decisions}
\label{sec:modelling_decisions}
The numerical model of the ballasted track is based on the following modeling decisions:
\begin{itemize}
    \item The ballast particles are represented as spheres, and the effect of the angular shape of real ballast on
    interlocking is approximated by a rolling resistance model.
    \item The particles are treated as rigid bodies that interact through small overlaps at the contact points.
    Particle breakage, abrasion, and wear are not considered.
    \item All ballast particles share the same material properties, and the contact parameters are constant throughout
    each simulation stage.
    \item The sleepers are represented as rigid boxes, and each rail is represented as a multibody system of rigid
    segments connected by co-rotational beam bonds (Section~\ref{sec:beam-theory}).
    \item The external loading consists of the vertical bridge vibration, prescribed as a motion of the base, and the
    thermally induced rail force. In the full-scale model, the rail force is applied as an axial compressive force at
    the rail ends; in the validation setup, it is represented by a horizontal force on the sleeper.
\end{itemize}

\section{Model validation and verification}
In this section, the \ac{DEM} model of the ballast--sleeper system is first validated against vibrating-table
experiments, and the multibody rail model is then verified against the analytical solution of an
Euler--Bernoulli cantilever.

\subsection{\ac{DEM} validation}
\label{sec:dem_validation}
This section describes the numerical setup of the validation case and compares the simulated sleeper
displacement with the experimental data.
\subsubsection{Simulation setup}
The vibration of a railway bridge deck can be reproduced at a smaller scale using a vibrating table setup.
The \ac{DEM} model is therefore validated against the vibrating table experiments reported by \citet{baessler2025ballasted}.
The simulation setup of the vibrating table is shown in Figure~\ref{fig:dem_validation}(a).
The dimensions of the simulation domain and the sleeper are chosen identical to those of the experimental setup,
and the simulation parameters are summarized in Table~\ref{tab:validation_simulation_parameters}.

Before the loads are applied, a settled ballast bed with an embedded sleeper is prepared. The ballast bed is formed by
generating particles on a regular grid, with diameters uniformly distributed between 30~mm and 60~mm, and allowing them to
fall under gravity until their average velocity approaches zero, indicating an equilibrium state.
\begin{table}[ht]
\centering
\caption{Simulation parameters used in the ballast-sleeper validation setup for \ac{DEM}.}
\label{tab:validation_simulation_parameters}
\begin{tabular}{ll}
\hline
Parameter & Value \\
\hline
Domain size & $1.4 \times 1.04 \times 0.6$~m \\
Sleeper size & $0.6 \times 0.3 \times 0.22$~m \\
Particle diameter & 0.03--0.06~m \\
Time step size & $1\times10^{-6}$~s \\
Collision time & $1\times10^{-4}$~s \\
Contact stiffness & $1\times10^{8}$~N/m \\
Number of particles & $10,000$ \\
\hline
\end{tabular}
\end{table}
During bed formation, rolling resistance is disabled for the particle--particle and particle--wall contacts, and lower
friction coefficients are used (Table~\ref{tab:friction_coefficients_bed}). This yields a dense and stable packing with low
porosity and without voids between the particles. The high friction coefficients used in the subsequent loading stages ensure 
that the ballast particles resist relative motion effectively, providing realistic mechanical behavior under applied loads 
\citep{khatibi2021numerical,chalabii2022effect}.

The sleeper is placed above the settled bed, allowed to fall under gravity onto the ballast surface, and inserted into the
bed by a vertical harmonic force with an amplitude of 20~kN and a frequency of 1~Hz. The cyclic force causes the particles
beneath and around the sleeper to rearrange and densify locally, until approximately 95\% of the sleeper height is embedded
and its top surface is nearly level with the surrounding ballast. Rolling resistance is then enabled for the
particle--particle and particle--sleeper contacts, as well as between the sleeper and the walls.

With the sleeper embedded in the equilibrated ballast bed, the field loading conditions are applied using the friction
coefficients given in Table~\ref{tab:friction_coefficients_post}. The excitation generated by passing trains is represented
by a vertical vibration of the ballast bed, while a horizontal force is applied simultaneously to the
sleeper to represent the lateral loads arising from thermally induced compression of the rails. The sleeper
displacement is recorded throughout the loading cycles and compared with the experimental measurements.
\begin{table}[H]
\centering
\caption{Friction coefficients used during bed generation in the ballast-sleeper validation setup for \ac{DEM}.}
\label{tab:friction_coefficients_bed}
\begin{tabular}{lll}
\hline
Friction & Particle-particle & Particle-wall \\
\hline
Dynamic ($\mu$) & 0.3 & 0.3 \\
Rolling ($\mu_r$) & 0 (disabled) & 0 (disabled) \\
\hline
\end{tabular}
\end{table}

\begin{table}[H]
\centering
\caption{Friction coefficients used during post-settlement loading in the ballast-sleeper validation setup for \ac{DEM}.}
\label{tab:friction_coefficients_post}
\begin{tabular}{lll}
\hline
Friction & Particle-particle & Particle-wall \\
\hline
Dynamic ($\mu$) & 0.98 & 0.5 \\
Rolling ($\mu_r$) & 0.68 & 0.5 \\
\hline
\end{tabular}
\end{table}
\subsubsection{Validation results}
The developed model is validated by comparing the obtained 
results with the experimental data under identical operational conditions. The validation process entailed a comparison 
of the displacement of the sleeper, induced by a constant horizontal force applied to the sleeper on a vibrating table, 
as outlined by \citet{baessler2025ballasted}.
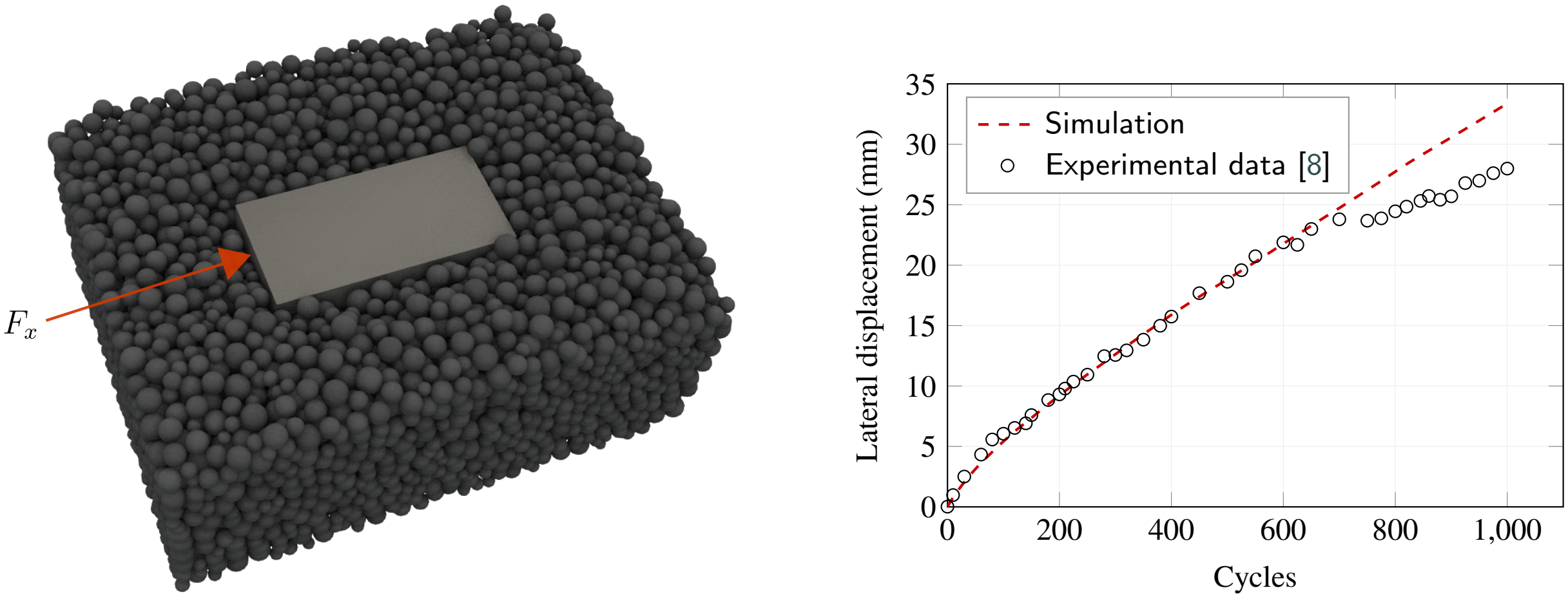
\begin{figure*}
  \centering
  \begin{minipage}[b]{0.48\textwidth}
    \centering
    \includegraphics[width=\linewidth]{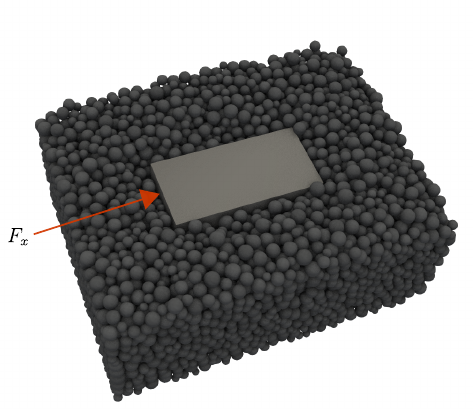}
  \end{minipage}\hfill
  \begin{minipage}[b]{0.48\textwidth}
    \centering
\begin{tikzpicture}
  \begin{axis}[
      width=\linewidth,
      height=0.75\linewidth,
      font=\rmfamily,
      xlabel={Cycles},
      ylabel={Lateral displacement (mm)},
      xmin=0, xmax=1100,
      ymin=0, ymax=35,
      xtick={0,200,400,600,800,1000},
      ytick={0,5,10,15,20,25,30,35},
      enlargelimits=false,
      grid=major,
      grid style={gray!15, very thin},
      tick align=inside,
      legend pos=north west,
      legend cell align=left,
      legend style={draw=black!40, font=\small},
    ]
    \addplot[red!80!black, dashed, thick] coordinates {
      (0,0.0000)
      (5,0.4121)
      (10,0.7724)
      (15,1.1119)
      (20,1.4366)
      (25,1.7427)
      (30,2.0431)
      (35,2.3310)
      (40,2.6100)
      (45,2.8761)
      (50,3.1354)
      (55,3.3857)
      (60,3.6279)
      (65,3.8619)
      (70,4.0899)
      (75,4.3174)
      (80,4.5441)
      (85,4.7707)
      (90,4.9945)
      (95,5.2067)
      (100,5.4174)
      (105,5.6260)
      (110,5.8352)
      (115,6.0422)
      (120,6.2473)
      (125,6.4317)
      (130,6.6179)
      (135,6.8037)
      (140,6.9881)
      (145,7.1733)
      (150,7.3592)
      (155,7.5463)
      (160,7.7377)
      (165,7.9301)
      (170,8.1189)
      (175,8.3061)
      (180,8.4923)
      (185,8.6758)
      (190,8.8592)
      (195,9.0419)
      (200,9.2223)
      (205,9.4017)
      (210,9.5777)
      (215,9.7534)
      (220,9.9299)
      (225,10.1046)
      (230,10.2778)
      (235,10.4510)
      (240,10.6229)
      (245,10.7925)
      (250,10.9596)
      (255,11.1238)
      (260,11.2868)
      (265,11.4512)
      (270,11.6156)
      (275,11.7812)
      (280,11.9475)
      (285,12.1154)
      (290,12.2864)
      (295,12.4555)
      (300,12.6245)
      (305,12.7936)
      (310,12.9611)
      (315,13.1270)
      (320,13.2936)
      (325,13.4595)
      (330,13.6261)
      (335,13.7915)
      (340,13.9573)
      (345,14.1243)
      (350,14.2878)
      (355,14.4446)
      (360,14.6022)
      (365,14.7616)
      (370,14.9210)
      (375,15.0822)
      (380,15.2450)
      (385,15.4073)
      (390,15.5691)
      (395,15.7301)
      (400,15.8872)
      (405,16.0451)
      (410,16.2020)
      (415,16.3554)
      (420,16.5078)
      (425,16.6583)
      (430,16.8061)
      (435,16.9563)
      (440,17.1039)
      (445,17.2491)
      (450,17.3933)
      (455,17.5375)
      (460,17.6825)
      (465,17.8278)
      (470,17.9701)
      (475,18.1103)
      (480,18.2509)
      (485,18.3915)
      (490,18.5326)
      (495,18.6758)
      (500,18.8208)
      (505,18.9671)
      (510,19.1126)
      (515,19.2547)
      (520,19.3987)
      (525,19.5427)
      (530,19.6862)
      (535,19.8293)
      (540,19.9737)
      (545,20.1205)
      (550,20.2692)
      (555,20.4175)
      (560,20.5669)
      (565,20.7167)
      (570,20.8674)
      (575,21.0191)
      (580,21.1705)
      (585,21.3228)
      (590,21.4737)
      (595,21.6250)
      (600,21.7762)
      (605,21.9236)
      (610,22.0709)
      (615,22.2179)
      (620,22.3640)
      (625,22.5111)
      (630,22.6603)
      (635,22.8093)
      (640,22.9585)
      (645,23.1094)
      (650,23.2613)
      (655,23.4111)
      (660,23.5591)
      (665,23.7076)
      (670,23.8552)
      (675,24.0016)
      (680,24.1454)
      (685,24.2900)
      (690,24.4358)
      (695,24.5809)
      (700,24.7262)
      (705,24.8727)
      (710,25.0205)
      (715,25.1693)
      (720,25.3170)
      (725,25.4653)
      (730,25.6142)
      (735,25.7640)
      (740,25.9149)
      (745,26.0663)
      (750,26.2178)
      (755,26.3671)
      (760,26.5168)
      (765,26.6673)
      (770,26.8186)
      (775,26.9708)
      (780,27.1234)
      (785,27.2768)
      (790,27.4306)
      (795,27.5838)
      (800,27.7376)
      (805,27.8915)
      (810,28.0454)
      (815,28.1977)
      (820,28.3485)
      (825,28.4974)
      (830,28.6410)
      (835,28.7842)
      (840,28.9256)
      (845,29.0637)
      (850,29.2009)
      (855,29.3358)
      (860,29.4715)
      (865,29.6082)
      (870,29.7448)
      (875,29.8818)
      (880,30.0189)
      (885,30.1574)
      (890,30.2951)
      (895,30.4323)
      (900,30.5696)
      (905,30.7078)
      (910,30.8467)
      (915,30.9862)
      (920,31.1232)
      (925,31.2615)
      (930,31.4017)
      (935,31.5429)
      (940,31.6835)
      (945,31.8229)
      (950,31.9628)
      (955,32.1025)
      (960,32.2429)
      (965,32.3832)
      (970,32.5243)
      (975,32.6664)
      (980,32.8072)
      (985,32.9476)
      (990,33.0903)
      (995,33.2341)
    };
    \addlegendentry{Simulation}
    \addplot[only marks, mark=o, mark size=1.8pt, black] coordinates {
      (0,0.016)
      (10,0.974)
      (30,2.507)
      (60,4.327)
      (80,5.573)
      (100,6.052)
      (120,6.531)
      (140,6.914)
      (150,7.593)
      (180,8.838)
      (200,9.309)
      (210,9.788)
      (225,10.363)
      (250,10.938)
      (280,12.470)
      (300,12.566)
      (320,12.949)
      (350,13.833)
      (380,14.986)
      (400,15.744)
      (450,17.681)
      (500,18.627)
      (525,19.585)
      (550,20.735)
      (600,21.884)
      (625,21.680)
      (650,22.992)
      (700,23.792)
      (750,23.679)
      (775,23.871)
      (800,24.454)
      (820,24.841)
      (845,25.316)
      (860,25.720)
      (880,25.412)
      (900,25.695)
      (925,26.792)
      (950,26.985)
      (975,27.611)
      (1000,27.990)
    };
    \addlegendentry{Experimental data~\cite{baessler2025ballasted}}
  \end{axis}
\end{tikzpicture}
  \end{minipage}
\caption{Validation of the DEM model.
  (a) Simulation setup based on the experimental configuration \citep{baessler2025ballasted} of a sleeper on a vibrating ballast bed.
  (b) Comparison of simulated and measured lateral sleeper displacement.}
  \label{fig:dem_validation}
\end{figure*}
A constant horizontal load of 1 kN was applied to the sleeper while the ballast bed was vibrated 
at a frequency of 30 Hz, with a constant acceleration amplitude of 0.35g. The lateral displacement 
was subsequently measured up to 1000 cycles and compared with the experimental data.

Figure~\ref{fig:dem_validation} (b) shows the comparison between the simulated and experimental lateral sleeper
displacement. Evaluated at the measured cycles, the mean absolute error is $1.4$~mm
with mean absolute percentage error remaining below $10\%$, and the maximum absolute error is $5.1$~mm
at 975 cycles.

The deviations between the numerical and experimental results become more pronounced at higher loading cycles. 
This behavior may be associated with the simplified spherical ballast particles adopted in the DEM simulation, 
which tend to provide lower interlocking and lateral resistance compared to real ballast aggregates used in the 
experiments. As a result, the predicted sleeper resistance is comparatively lower at later stages of loading. 
Despite these deviations, the overall comparison indicates good agreement and demonstrates the capability of
the DEM model to capture the lateral displacement behavior with acceptable accuracy.
\subsection{Multibody verification}
To verify that the corotational beam-bond formulation introduced in
Section~\ref{sec:beam-theory},
the rail model was tested against the classical Euler--Bernoulli cantilever benchmark. 
The identical bond implementation used in the full track simulation was employed here, only the
boundary and loading conditions were simplified, so that the validation focuses on the
same force law that governs the rail in the full track simulation.

A single straight rail segment was represented as a chain of rigid boxes placed
end-to-end along the $x$-axis and connected by beam bonds. Every box represents a segment of the rail.
The root box was fully fixed, reproducing the clamped support of a
cantilever, and a transverse point load $P$ was applied to the free-end box in the
lateral ($y$) direction. The geometry, material, loading and solver parameters are
given in Table~\ref{tab:cantilever_parameters}. To update the tip deflection, the 
equations of motion were integrated over time using the semi-implicit 
Euler method until the system reached static equilibrium.
\begin{table}[htbp]
  \centering
  \caption{Parameters of the cantilever verification model.}
  \label{tab:cantilever_parameters}
  \begin{tabular}{ll}
    \toprule
    Parameter & Value \\
    \midrule
    Number of boxes / beam bonds & 10 / 9 \\
    Box dimensions (length $\times$ width $\times$ height) & $2.0 \times 1.0 \times 1.0$~m \\
    Box mass & 100~kg \\
    Span (clamp to tip) $L$ & 18~m \\
    Young's modulus $E$ & $1.0 \times 10^{7}$~Pa \\
    Poisson's ratio $\nu$ & 0.3 \\
    Second moment of area $I$ & $8.33 \times 10^{-2}$~m$^4$ \\
    Flexural rigidity $EI$ & $8.33 \times 10^{5}$~N\,m$^2$ \\
    Tip load $P$ (lateral, $y$) & 1000~N \\
    Boundary conditions & Root fully fixed, tip free \\
    Time integrator & Semi-implicit (symplectic) Euler \\
    Time step $\Delta t$ & $1 \times 10^{-4}$~s \\
    Velocity tolerance & $1 \times 10^{-3}$~m\,s$^{-1}$ \\
    Tip-deflection change tolerance & $1 \times 10^{-5}$~m \\
    \bottomrule
  \end{tabular}
\end{table}
The static solution was obtained by dynamic relaxation, in which a viscous force and torque proportional to the absolute
velocity of each body were applied. Since these terms vanish at static equilibrium, they affect only the rate of
convergence and not the converged deflection. Dynamic relaxation was used only for this verification and not in the
track simulations. Equilibrium was assumed once the maximum body velocity and the change in tip deflection fell below
the tolerances in Table~\ref{tab:cantilever_parameters}.
\subsubsection{Verification results}
\label{subsec:Verification-results}
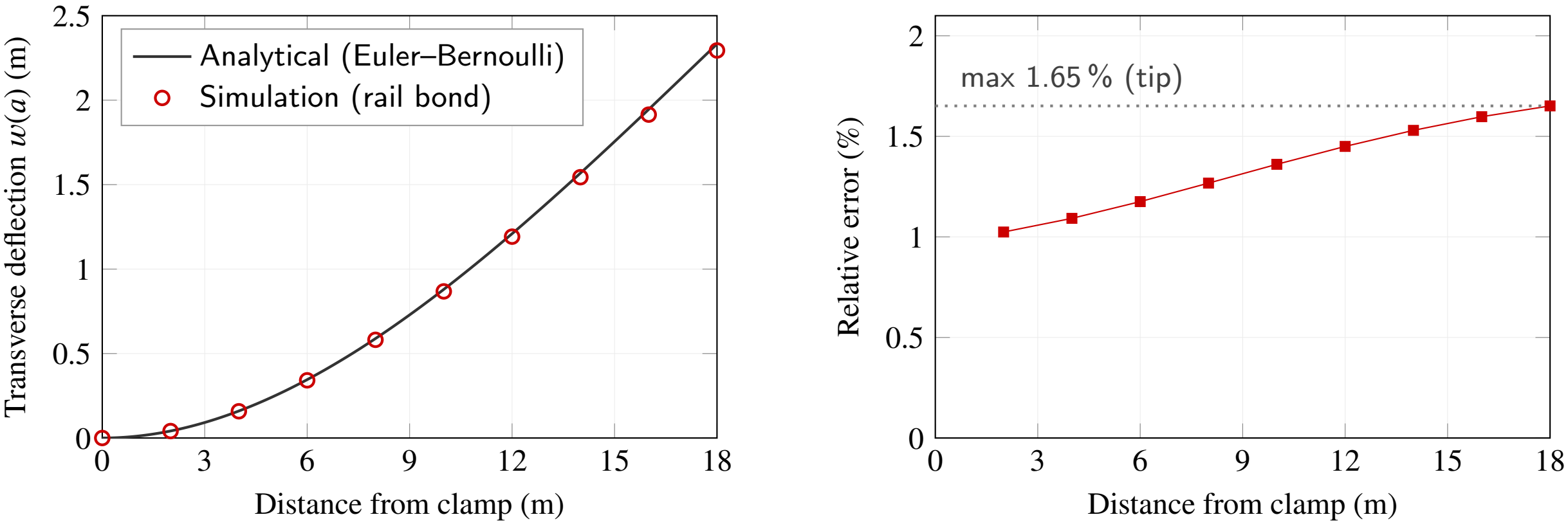
\begin{figure}
  \centering
  \begin{minipage}[b]{0.48\linewidth}
    \centering
\begin{tikzpicture}
  \begin{axis}[
      width=\linewidth,
      height=0.75\linewidth,
      font=\rmfamily,
      xlabel={Distance from clamp (m)},
      xmin=0, xmax=18,
      xtick={0,3,6,9,12,15,18},
      enlargelimits=false,
      grid=major,
      grid style={gray!15, very thin},
      tick align=inside,
      ylabel={Transverse deflection $w(a)$ (m)},
      ymin=0, ymax=2.5,
      ytick={0,0.5,1.0,1.5,2.0,2.5},
      legend pos=north west,
      legend cell align=left,
      legend style={draw=black!40, font=\small},
    ]
    \addplot[black!80, thick] coordinates {
      (0.000,0.00000)
      (0.090,0.00009)
      (0.181,0.00035)
      (0.271,0.00079)
      (0.362,0.00140)
      (0.452,0.00219)
      (0.543,0.00315)
      (0.633,0.00428)
      (0.724,0.00558)
      (0.814,0.00705)
      (0.905,0.00869)
      (0.995,0.01049)
      (1.085,0.01247)
      (1.176,0.01461)
      (1.266,0.01691)
      (1.357,0.01938)
      (1.447,0.02201)
      (1.538,0.02481)
      (1.628,0.02777)
      (1.719,0.03088)
      (1.809,0.03416)
      (1.899,0.03760)
      (1.990,0.04119)
      (2.080,0.04494)
      (2.171,0.04885)
      (2.261,0.05291)
      (2.352,0.05713)
      (2.442,0.06150)
      (2.533,0.06603)
      (2.623,0.07070)
      (2.714,0.07553)
      (2.804,0.08051)
      (2.894,0.08563)
      (2.985,0.09091)
      (3.075,0.09633)
      (3.166,0.10190)
      (3.256,0.10761)
      (3.347,0.11347)
      (3.437,0.11947)
      (3.528,0.12562)
      (3.618,0.13191)
      (3.709,0.13834)
      (3.799,0.14490)
      (3.889,0.15161)
      (3.980,0.15846)
      (4.070,0.16545)
      (4.161,0.17257)
      (4.251,0.17982)
      (4.342,0.18722)
      (4.432,0.19474)
      (4.523,0.20240)
      (4.613,0.21020)
      (4.704,0.21812)
      (4.794,0.22617)
      (4.884,0.23436)
      (4.975,0.24267)
      (5.065,0.25111)
      (5.156,0.25968)
      (5.246,0.26837)
      (5.337,0.27719)
      (5.427,0.28613)
      (5.518,0.29520)
      (5.608,0.30439)
      (5.698,0.31370)
      (5.789,0.32313)
      (5.879,0.33268)
      (5.970,0.34235)
      (6.060,0.35214)
      (6.151,0.36205)
      (6.241,0.37207)
      (6.332,0.38221)
      (6.422,0.39246)
      (6.513,0.40282)
      (6.603,0.41330)
      (6.693,0.42389)
      (6.784,0.43459)
      (6.874,0.44540)
      (6.965,0.45633)
      (7.055,0.46735)
      (7.146,0.47849)
      (7.236,0.48973)
      (7.327,0.50108)
      (7.417,0.51254)
      (7.508,0.52409)
      (7.598,0.53575)
      (7.688,0.54752)
      (7.779,0.55938)
      (7.869,0.57135)
      (7.960,0.58341)
      (8.050,0.59557)
      (8.141,0.60783)
      (8.231,0.62019)
      (8.322,0.63264)
      (8.412,0.64519)
      (8.503,0.65783)
      (8.593,0.67057)
      (8.683,0.68339)
      (8.774,0.69631)
      (8.864,0.70932)
      (8.955,0.72242)
      (9.045,0.73561)
      (9.136,0.74888)
      (9.226,0.76225)
      (9.317,0.77570)
      (9.407,0.78923)
      (9.497,0.80285)
      (9.588,0.81655)
      (9.678,0.83034)
      (9.769,0.84420)
      (9.859,0.85815)
      (9.950,0.87218)
      (10.040,0.88628)
      (10.131,0.90047)
      (10.221,0.91473)
      (10.312,0.92907)
      (10.402,0.94348)
      (10.492,0.95797)
      (10.583,0.97253)
      (10.673,0.98716)
      (10.764,1.00187)
      (10.854,1.01665)
      (10.945,1.03150)
      (11.035,1.04641)
      (11.126,1.06140)
      (11.216,1.07645)
      (11.307,1.09157)
      (11.397,1.10676)
      (11.487,1.12201)
      (11.578,1.13732)
      (11.668,1.15270)
      (11.759,1.16814)
      (11.849,1.18364)
      (11.940,1.19920)
      (12.030,1.21482)
      (12.121,1.23050)
      (12.211,1.24623)
      (12.302,1.26203)
      (12.392,1.27788)
      (12.482,1.29378)
      (12.573,1.30974)
      (12.663,1.32575)
      (12.754,1.34182)
      (12.844,1.35793)
      (12.935,1.37410)
      (13.025,1.39031)
      (13.116,1.40658)
      (13.206,1.42289)
      (13.296,1.43925)
      (13.387,1.45566)
      (13.477,1.47211)
      (13.568,1.48861)
      (13.658,1.50515)
      (13.749,1.52173)
      (13.839,1.53835)
      (13.930,1.55502)
      (14.020,1.57172)
      (14.111,1.58847)
      (14.201,1.60525)
      (14.291,1.62207)
      (14.382,1.63892)
      (14.472,1.65581)
      (14.563,1.67274)
      (14.653,1.68970)
      (14.744,1.70669)
      (14.834,1.72372)
      (14.925,1.74077)
      (15.015,1.75786)
      (15.106,1.77497)
      (15.196,1.79211)
      (15.286,1.80929)
      (15.377,1.82648)
      (15.467,1.84371)
      (15.558,1.86095)
      (15.648,1.87823)
      (15.739,1.89552)
      (15.829,1.91284)
      (15.920,1.93018)
      (16.010,1.94754)
      (16.101,1.96492)
      (16.191,1.98231)
      (16.281,1.99973)
      (16.372,2.01716)
      (16.462,2.03461)
      (16.553,2.05207)
      (16.643,2.06955)
      (16.734,2.08704)
      (16.824,2.10454)
      (16.915,2.12206)
      (17.005,2.13958)
      (17.095,2.15712)
      (17.186,2.17466)
      (17.276,2.19221)
      (17.367,2.20977)
      (17.457,2.22734)
      (17.548,2.24491)
      (17.638,2.26248)
      (17.729,2.28006)
      (17.819,2.29764)
      (17.910,2.31523)
      (18.000,2.33281)
    };
    \addlegendentry{Analytical (Euler--Bernoulli)}
    \addplot[only marks, mark=o, mark size=2pt, red!80!black, thick] coordinates {
      (0.0,0.000000)
      (2.0,0.041174)
      (4.0,0.158253)
      (6.0,0.341539)
      (8.0,0.581339)
      (10.0,0.868027)
      (12.0,1.192066)
      (14.0,1.544017)
      (16.0,1.914521)
      (18.0,2.294286)
    };
    \addlegendentry{Simulation (rail bond)}
  \end{axis}
\end{tikzpicture}
  \end{minipage}\hfill
  \begin{minipage}[b]{0.48\linewidth}
    \centering
\begin{tikzpicture}
  \begin{axis}[
      width=\linewidth,
      height=0.75\linewidth,
      font=\rmfamily,
      xlabel={Distance from clamp (m)},
      xmin=0, xmax=18,
      xtick={0,3,6,9,12,15,18},
      enlargelimits=false,
      grid=major,
      grid style={gray!15, very thin},
      tick align=inside,
      ylabel={Relative error (\%)},
      ymin=0, ymax=2.1,
    ]
    \addplot[red!80!black, thin, mark=square*, mark size=1.4pt] coordinates {
      (2.0,1.0244)
      (4.0,1.0923)
      (6.0,1.1755)
      (8.0,1.2675)
      (10.0,1.3610)
      (12.0,1.4500)
      (14.0,1.5299)
      (16.0,1.5978)
      (18.0,1.6514)
    };
    \addplot[gray, dotted, thick] coordinates { (0,1.6514) (18,1.6514) };
    \node[anchor=south west, font=\small, gray!50!black] at (axis cs:0.4,1.6514)
      {max 1.65\,\% (tip)};
  \end{axis}
\end{tikzpicture}
  \end{minipage}
  \caption{Deflection along the cantilever beam.
    (a) Comparison of the simulated and analytical deflections.
    (b) Relative error of the simulated deflection with respect to the analytical solution.}
  \label{fig:cantilever}
\end{figure}

The simulation attained static equilibrium after $2.84 \times 10^{5}$ steps, at which point the maximum residual velocity in the 
system was below $10^{-4}$. This confirmed that a genuine static state, rather than an instantaneous sample of an oscillation, 
had been attained. In Figure~\ref{fig:cantilever} (a), the converged transverse deflection $w(x)$ at each node is compared with the analytical 
Euler–Bernoulli prediction $w(x) = Px^{2}(3L-x)/(6EI)$.
The simulated deflection profile follows the analytical curve closely over the
entire span, with the relative error increasing monotonically from about $1.0\%$
near the support to $1.65\%$ at the free end as shown in Figure~\ref{fig:cantilever} (b). The tip deflection of $2.294$ agrees
with the theoretical value $PL^{3}/(3EI) = 2.333$ to within $1.65\%$. 

The minor, yet systematic, under-prediction can be anticipated as a consequence of 
the discrete representation. Contrary to Euler–Bernoulli theory, which overlooks 
transverse shear, the finite-length rigid segments connected by the slope-deflection 
bond exhibit a modest degree of shear deformation, thereby ensuring the discrete beam 
exhibits marginal compliance in comparison to the ideal thin-beam solution.

The magnitude and monotonic growth of the error towards the tip are consistent with 
this interpretation, and the overall agreement to better than $2\%$ confirms that the 
beam-bond model reproduces the correct flexural stiffness of the rail. This verifies 
the elastic response of the bond used throughout the subsequent track-settlement simulations.
\section{Full-scale bridge setup}
\begin{figure}
  \centering
  \includegraphics[width=0.8\linewidth]{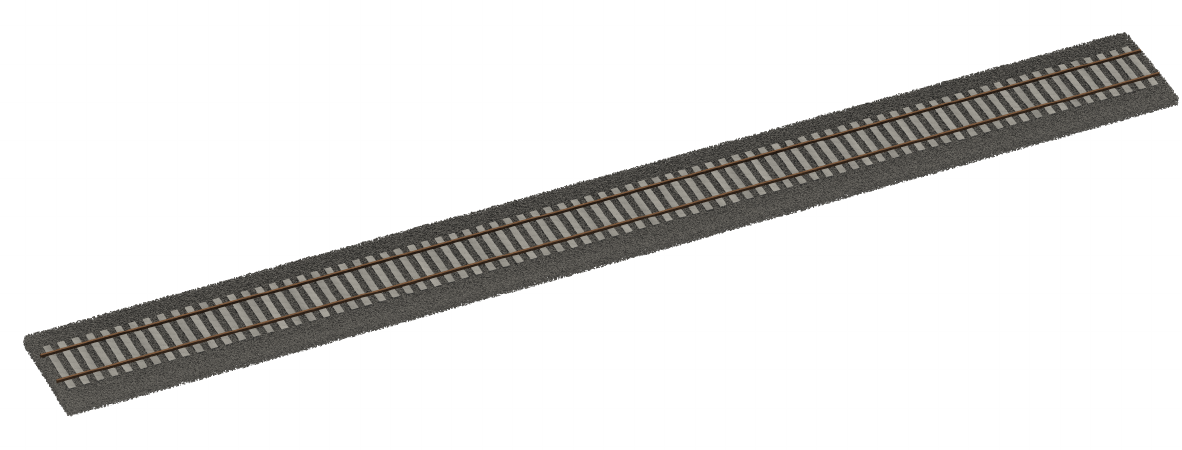}
  \caption{Full-scale DEM-multibody model of the ballasted track on the vibrating bridge.}
  \label{fig:fullscale_setup}
\end{figure}

\begin{figure*}
  \centering
  \begin{subfigure}[c]{0.48\textwidth}
    \centering
    \includegraphics[width=\linewidth]{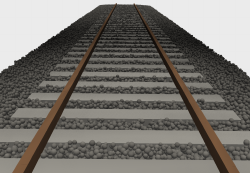}
    \caption{Front view}
    \label{fig:fullscale_setup_front}
  \end{subfigure}
  \hfill
  \begin{subfigure}[c]{0.48\textwidth}
    \centering
    \includegraphics[width=\linewidth]{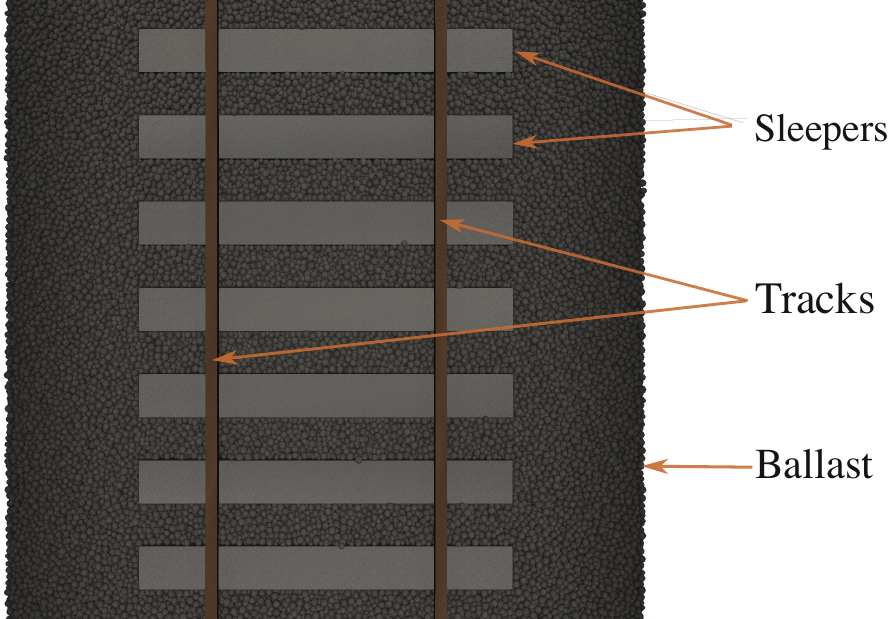}
    \caption{Top view}
    \label{fig:fullscale_parts}
  \end{subfigure}
  \caption{(a) Front view along the track, (b) Top view of the track.}
  \label{fig:fullscale_setup_views}
\end{figure*}

\paragraph{Ballast--sleeper setup for the full-scale simulation.}
The numerical setup is extended to a full-scale simulation of a vibrating bridge compared to the validation setup to capture the dynamic behavior of the track system under realistic loading conditions.
The visual representation of the full-scale setup is shown in Figure~\ref{fig:fullscale_setup}. Figures~\ref{fig:fullscale_setup_front} and \ref{fig:fullscale_parts} show the
front view and components of the track setup.

To model a full-scale bridge track, the sleepers are first placed at their final positions with a spacing of 
0.6~m and held fixed, i.e., their positions and orientations are not updated. Subsequently, the particles fall 
under gravity to form a bed around the sleepers. In the second stage, the system is subjected to vibrations at a 
frequency of 30~Hz, which allows the particles to rearrange and settle. The particles located on top of the 
sleepers are then removed. In the third stage, once the average particle velocity is close to zero, the sleepers 
are released and the whole system settles under gravity. To compact the bed and fill the remaining voids, a vertical periodic force with a frequency of 30~Hz is finally 
applied to the sleepers, so that the sleepers settle into the ballast bed and the particles rearrange into a 
stable configuration.

\paragraph{Rail setup for the full-scale simulation.}
To study how the track structure responds to a lateral misalignment, vibrational loads and compression forces due to temperature, the ballast-sleeper setup alone is not enough. 
The sleepers are held together by two continuous rails. Each rail in this full-scale bridge system is modeled as a sequence of rigid
segments within a multibody framework.

This rail--sleeper coupling is the only direct rail support mechanism in the model. No direct
rail--sleeper box--box contact is used. Consequently, all support transfer from rail to sleeper is
channeled through the coupling elements, while the sleeper--ballast interaction remains resolved by
DEM contact.

These rails carry axial (e.g.\ thermal) compression, resist
lateral bending, and spread a local disturbance over many sleeper bays. We therefore add a
discrete multibody model of the rails on top of the granular assembly. Rails, sleepers and
ballast are all rigid bodies in the same simulation. They differ only in how they interact:
\begin{itemize}
  \item ballast--ballast, ballast-wall and ballast--sleeper interactions use DEM contacts~\ref{sec:dem}
  \item rail--rail interactions use co-rotational \emph{beam bonds} (force elements)~\ref{sec:rail_rail_interaction}.
  \item rail--sleeper interactions use visco-elastic \emph{rail-pad} force elements~\ref{sec:rail-sleeper interaction}
\end{itemize}
All forces and torques are summed per body. Every body, whether a ballast stone, a sleeper or a rail
segment, is then advanced by the same rigid-body integrator. This keeps the coupling between the
granular and the structural parts of the track monolithic and explicit in time.

Each of the two rail lines is split into $N_s = 2(N_\mathrm{sl}-1)+1$ rigid steel segments. With
$N_\mathrm{sl}=81$ sleepers this gives $N_s=161$. Segments alternate between an
\emph{on-sleeper} segment placed directly above each sleeper and a \emph{gap} segment
centered between two neighboring sleepers. Every segment is a box of size
$b\times\ell\times h = 0.08\times0.30\times0.12~\mathrm{m}^3$ with density
$\rho_r = 7500~\mathrm{kg\,m^{-3}}$. The segment length $\ell$ equals half the sleeper spacing,
so the segments tile the track continuously. At both
ends, each rail line is extended by one extra segment that is held fixed in space. This clamps
the rail ends and represents the continuation of the track beyond the simulated domain.

\paragraph{Initial misalignment.}
\label{par:misalignment}
\begin{figure*}
  \centering
\begin{tikzpicture}[
    x=0.6cm, y=0.75cm,
    declare function={delta(\s) = and(\s > 4.5, \s < 11.5) * 0.35 * (1 - cos(360*(\s - 4.5)/7));},
    sleeper/.style={draw=black!70, fill=black!25, line width=0.4pt},
    rail/.style={line width=2.2pt, black},
    ref/.style={dashed, gray, line width=0.6pt},
    force/.style={-{Stealth[length=2.5mm]}, line width=1.1pt, red!75!black},
    dim/.style={{Stealth[length=1.6mm]}-{Stealth[length=1.6mm]}, line width=0.6pt},
    lbl/.style={font=\footnotesize},
  ]

  \fill[gray!12] (-0.4,-1.75) rectangle (16.4,2.45);

  \draw[densely dotted, gray] (4.5,-1.95) -- (4.5,2.45);
  \draw[densely dotted, gray] (11.5,-1.95) -- (11.5,2.45);
  \draw[dash dot, gray] (8,-1.95) -- (8,2.45) node[above, lbl, black] {$y_c$};
  \draw[gray!40!black] -- (15.2,-1.57)
  node[below, lbl, black] {...81 Sleepers};
  \foreach \i in {0,...,32}{
    \pgfmathsetmacro{\yy}{0.5*\i}
    \pgfmathsetmacro{\dd}{delta(\yy)}
    \draw[sleeper] ({\yy-0.11},{-1.3+\dd}) rectangle ({\yy+0.11},{1.3+\dd});
  }

  \draw[ref] (0,0.85) -- (16,0.85);
  \draw[ref] (0,-0.85) -- (16,-0.85);

  \draw[rail] plot[domain=0:16, samples=241, smooth] (\x,{0.85+delta(\x)});
  \draw[rail] plot[domain=0:16, samples=241, smooth] (\x,{-0.85+delta(\x)});

\draw[dim] (8.25,0.85) -- (8.25,1.55);
\draw[gray!40!black, -{Stealth[length=1.8mm]}]
  (10.1,2.9) node[above, lbl, black] {Amplitude $A = 5$\,mm}
  -- (8.25,1.2);

  \draw[decorate, decoration={brace, amplitude=5pt, mirror}] (4.5,-1.95) -- (11.5,-1.95)
    node[midway, below=6pt, lbl] {Misalignment wavelength $L = 10$\,m};

  \foreach \yr in {0.85,-0.85}{
    \draw[force] (-1.6,\yr) -- (-0.05,\yr);
    \draw[force] (17.6,\yr) -- (16.05,\yr);
  }
  \node[lbl, red!75!black, above] at (-0.9,0.9)  {$F_\mathrm{ax}$};
  \node[lbl, red!75!black, above] at (16.9,0.9) {$F_\mathrm{ax}$};

\draw[gray!40!black, -{Stealth[length=1.8mm]}]
  (15.2,2.75) node[above, lbl, black] {Sleeper}
  -- (14.5,1.25);
  \draw[rail] (12.2,-2.45) -- (13.2,-2.45) node[right, lbl, black] {Misaligned rail};
  \draw[ref]  (12.2,-3.05) -- (13.2,-3.05) node[right, lbl, black] {Straight reference};

  \begin{scope}[shift={(-1.4,-2.7)}]
    \draw[-{Stealth[length=1.6mm]}] (0,0) -- (1.2,0) node[right, lbl] {$y$ (Track)};
    \draw[-{Stealth[length=1.6mm]}] (0,0) -- (0,1.0) node[above, lbl] {$x$ (Lateral)};
  \end{scope}

\end{tikzpicture}
  \caption{Schematic of the initial lateral misalignment of the track.}
  \label{fig:misalignment_schematic}
\end{figure*}
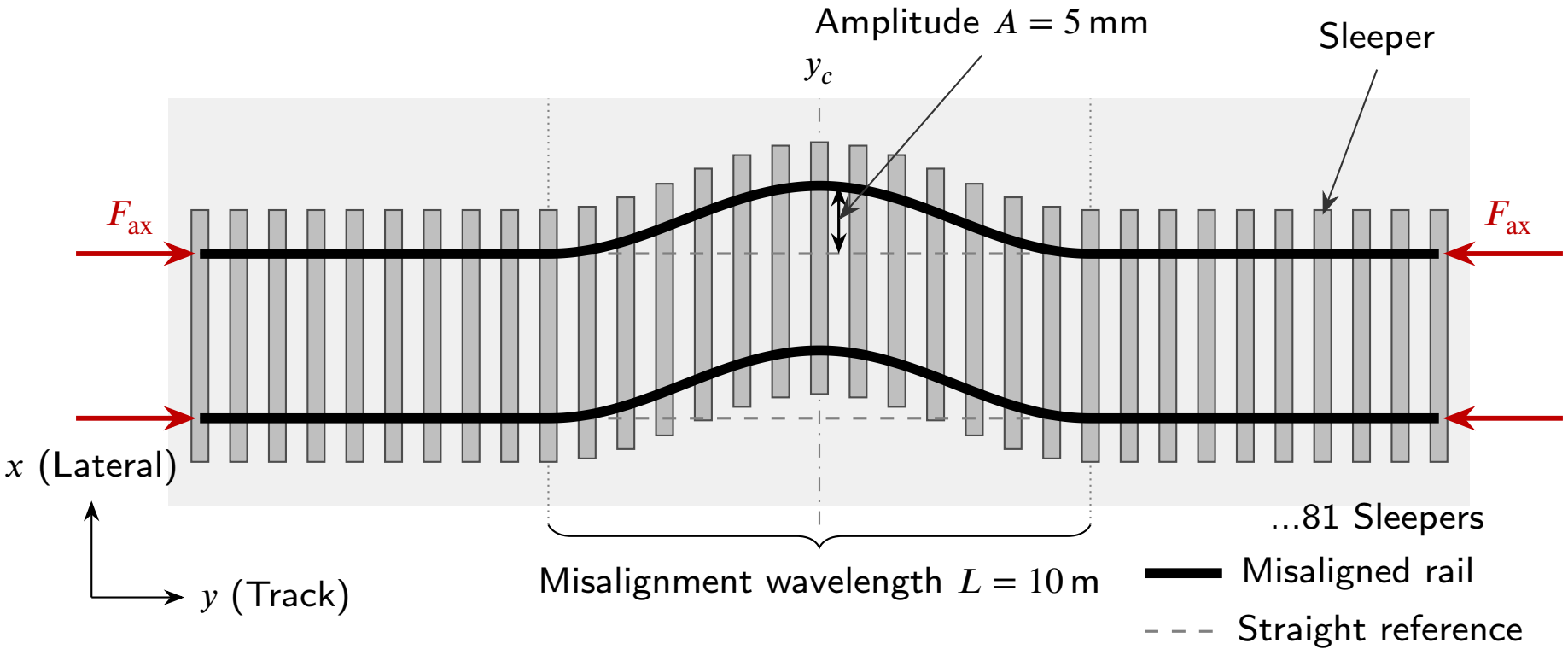
An initial lateral misalignment is applied to the rails as shown in Fig.~\ref{fig:misalignment_schematic}. It is important to note that the coordinate system used has
$x$ (lateral), $y$ (along the track) and $z$ (vertical) coordinates. The misalignment is
a single raised-cosine bump of amplitude $A$ and length $L_m$, centered on the
track \citep{baessler2025ballasted}:
\begin{equation}
  \delta(y) =
  \begin{cases}
    \dfrac{A}{2}\left[1-\cos\!\left(\dfrac{2\pi\,(y-y_0)}{L_m}\right)\right],
      & y_0 < y < y_0 + L_m,\\[6pt]
    0, & \text{otherwise},
  \end{cases}
  \qquad
  y_0 = y_c - \frac{L_m}{2},
  \label{eq:misalignment}
\end{equation}
where $y_c=\tfrac12\,(y_1+y_{N_s})$ is the midpoint between the first and last
of the $N_s$ sleepers. Both $\delta$ and $\delta'$ are zero at the ends of
the window, so the misaligned section joins the straight track smoothly. We
use $A=5\,\mathrm{mm}$ and $L_m=10\,\mathrm{m}$.

Each rail segment $l\in\{1,2\}$ is of length
$0.3\,\mathrm{m}$, placed alternately over a sleeper and over the gap between
two sleepers. The center of segment $s$ is
\begin{equation}
  \mathbf{x}_{l,s} =
  \bigl(\,x_b + \sigma_l\, e + \delta(y_s),\; y_s,\; z_s\,\bigr)^{\mathsf T},
  \qquad \sigma_l = \mp 1,
  \label{eq:railpos}
\end{equation}
where $x_b$ is the lateral position of the sleeper centerline, $e$ is the
lateral distance from that centerline to each rail, and $z_s$ is set from the
heights of the settled sleepers beneath it. The misalignment is applied by adding $\delta(y_s)$ to the lateral coordinate
of the center $\mathbf{x}_{l,s}$ of every rail segment $s$ on both rail lines
$l$, where $y_s$ is the segment's position along the track. Both rails receive the same
$\delta(y_s)$, so the distance between them is unchanged. The
peak of Eq.~\eqref{eq:misalignment} falls on the middle sleeper, so the maximum
offset $A$ is applied exactly at a rail pad. The fixed anchor segments that
clamp the rail ends are positioned with the same $\delta$.

The rest state of every force element is defined in this misaligned configuration, so the rail assembly is
stress-free in its initially bowed shape. Internal forces develop only in response to the applied loading:
the axial compression acts through the lateral eccentricity of the misaligned rail and is resisted at the
sleeper--ballast interface. The imposed misalignment thus seeds the lateral response without prestressing the model.

\paragraph{Vibrational loading and thermal compression.}
The final stage of the process involves the application of vertical vibrational loading to the system at a bridge natural 
frequency of 4.5 Hz, which is the bridge's natural frequency. Vibration is imposed by prescribing the vertical motion of the bottom boundary plates that support
the ballast bed. The floor is discretized into \(N_p=81\) rigid plate segments along the track
direction, and each plate is moved in \(z\) at every time step. The plate amplitudes are spatially
non-uniform and follow a half-sine envelope, so excitation is zero at both ends and maximum at the
center:
\[
A_p = A_{\max}\,\sin\!\left(\frac{\pi p}{N_p-1}\right), \qquad p=0,\dots,N_p-1 .
\]
The time law is harmonic with frequency \(f_v\), implemented as
\[
z_p(t)=z_0 + A_p\!\left[1-\cos\!\left(2\pi f_v t\right)\right].
\]
Thus, each plate oscillates between \(z_0\) and \(z_0+2A_p\), with period \(T=1/f_v\). In the
present simulations, \(f_v=4.5\) Hz and \(A_{\max}=4.38\times10^{-3}\) m, giving a peak base
acceleration \(a_{\max}=A_{\max}(2\pi f_v)^2\approx 3.5\) m/s\(^2\) at the center plate.

In addition to the vibrations, a constant inward axial load of 200~kN is applied at each rail end,
generating rail compression. The resulting load is transmitted to the sleepers through the
rail--sleeper coupling and subsequently to the ballast through DEM contact.
\begin{table}[htbp]
\centering
\caption{Simulation parameters used in the full-scale bridge model.}
\label{tab:fullscale_simulation_parameters}
\begin{tabular}{ll}
\hline
Parameter & Value \\
\hline
Domain size & $4.5 \times 49.2 \times 0.628$~m \\
Bridge length & 49.2~m \\
Sleeper size & $2.6 \times 0.3 \times 0.22$~m \\
Number of sleepers & 81 \\
Spacing between sleepers & 0.6~m \\
Number of particles & $1.3$ Million \\
Train & ICE 4 \\
Train passage speed & 155~km/h \\
Train length & 200~m \\
Time step size & $1\times10^{-6}$~s \\
Simulated duration (loading stage) & 26 vibration cycles (5.78~s) \\
Vibration frequency & 4.5~Hz \\
Vibration amplitude & $0.37g$ \\
\hline
\end{tabular}
\end{table}

\begin{table}[!ht]
  \centering
  \caption{Parameters of the multibody rail model.}
  \label{tab:rail_params}
  \begin{tabular}{llr}
    \toprule
    Quantity & Symbol & Value \\
    \midrule
    Segments per rail line / bonds per line & $N_s$ / -- & 161 / 162 \\
    Segment size & $b\times\ell\times h$ & $0.08\times0.30\times0.12$~m \\
    Rest length of bond & $L_0$ & 0.30~m \\
    Young's modulus / Poisson's ratio & $E$ / $\nu$ & 210~GPa / 0.3 \\
    Axial stiffness & $EA$ & $2.02\times10^{9}$~N \\
    Vertical / lateral bending stiffness (one rail) & $EI_2$ / $EI_3$ & $2.42\times10^{6}$ / $1.08\times10^{6}$~N\,m$^2$ \\
    Torsional stiffness & $GJ$ & $9.7\times10^{5}$~N\,m$^2$ \\
    Bond damping ratio & $\zeta$ & 0.1 \\
    Pad stiffness (lateral, vertical) & $k_\mathrm{lat}, k_\mathrm{vert}$ & $10^{8}$~N\,m$^{-1}$ \\
    Pad damping (lateral, vertical) & $c_\mathrm{lat}, c_\mathrm{vert}$ & $5\times10^{4}$~N\,s\,m$^{-1}$ \\
    Pad rotational stiffness & $k_\theta$ & $2\times10^{5}$~N\,m\,rad$^{-1}$ \\
    Misalignment amplitude / wavelength & $A$ / $L_m$ & 5~mm / 10~m \\
    Axial end load & $F_\mathrm{end}$ & 200~kN \\
    \bottomrule
  \end{tabular}
\end{table}
The lateral displacement of the sleepers is evaluated through the simulation of a single train passage over the bridge. In this simulation, the focus is on a 
high-speed train, namely an ICE 4, traveling at 155 km/h across a 49.2 m bridge. The corresponding simulation parameters are listed in Table~\ref{tab:fullscale_simulation_parameters} 
and are adopted from \citet{baessler2025ballasted}.
The bridge is supported by 81 sleepers.
The distance between the two sleepers is 0.6 m, and the height of the bed below the sleeper is 0.3 m. The length of the train is considered to be 200 m. 
The displacement of the sleeper is measured for each sleeper under vibrational loading and lateral forces for one train passage.

\section{Results}
\label{sec:results}
The results of the full-scale simulations are presented at two scales: first, the lateral displacement of
the sleepers along the bridge, and second, the displacement of the ballast particles around the most
displaced sleeper.
\paragraph{Lateral displacement of the sleepers}
\label{sec:sleeper_disp}
\begin{figure}[htbp]
    \centering
\definecolor{dxline}{HTML}{2A78D6}
\begin{tikzpicture}
  \begin{axis}[
      width=0.97\linewidth,
      height=0.38\linewidth,
      font=\rmfamily,
      xlabel={Sleeper no.},
      ylabel={Lateral displacement $d_x$ (mm)},
      xmin=0, xmax=82,
      ymin=-0.5, ymax=0.25,
      xtick={1,5,10,15,20,25,30,35,40,45,50,55,60,65,70,75,81},
      ytick={-0.5,-0.4,-0.3,-0.2,-0.1,0,0.1,0.2},
      yticklabel style={/pgf/number format/fixed, /pgf/number format/precision=1},
      enlargelimits=false,
      grid=major,
      grid style={gray!25, very thin},
      tick align=outside,
      legend style={draw=black!40, font=\small, at={(0.98,0.04)}, anchor=south east},
      legend cell align=left,
    ]
    \addplot[color=dxline, mark=o, mark size=1.2pt, thick, forget plot] coordinates {
      (1,0.0004)
      (2,0.0034)
      (3,0.0083)
      (4,0.0205)
      (5,0.0178)
      (6,0.0156)
      (7,0.0008)
      (8,0.0031)
      (9,0.0117)
      (10,0.0182)
      (11,0.0209)
      (12,0.0203)
      (13,0.0177)
      (14,0.0243)
      (15,0.0212)
      (16,0.0276)
      (17,0.0371)
      (18,0.0515)
      (19,0.0816)
      (20,0.0900)
      (21,0.1017)
      (22,0.1114)
      (23,0.1170)
      (24,0.1176)
      (25,0.1125)
      (26,0.1046)
      (27,0.0881)
      (28,0.0827)
      (29,0.0785)
      (30,0.0652)
      (31,0.0432)
      (32,0.0107)
      (33,-0.0405)
      (34,-0.1048)
      (35,-0.1764)
      (36,-0.2630)
      (37,-0.3457)
      (38,-0.4006)
      (39,-0.4277)
      (40,-0.4311)
      (41,-0.4190)
      (42,-0.4144)
      (43,-0.4084)
      (44,-0.3774)
      (45,-0.3253)
      (46,-0.2379)
      (47,-0.1513)
      (48,-0.0791)
      (49,-0.0178)
      (50,0.0390)
      (51,0.0693)
      (52,0.1044)
      (53,0.1332)
      (54,0.1346)
      (55,0.1310)
      (56,0.1284)
      (57,0.1213)
      (58,0.1178)
      (59,0.1214)
      (60,0.1274)
      (61,0.1398)
      (62,0.1627)
      (63,0.1773)
      (64,0.1804)
      (65,0.1684)
      (66,0.1340)
      (67,0.0940)
      (68,0.0734)
      (69,0.0657)
      (70,0.0521)
      (71,0.0504)
      (72,0.0599)
      (73,0.0611)
      (74,0.0572)
      (75,0.0527)
      (76,0.0382)
      (77,0.0323)
      (78,0.0284)
      (79,0.0158)
      (80,0.0085)
      (81,0.0009)
    };
    \addplot[only marks, mark=o, mark size=3.5pt, green!65!black, very thick] coordinates {(40,-0.4311)};
    \addlegendentry{Maximum: $-0.431$~mm (sleeper 40)}
  \end{axis}
\end{tikzpicture}
	\caption{Lateral displacement $d_x$ of the sleepers along the bridge after one train passage under combined
    rail compression (200~kN) and vertical base vibration at 4.5~Hz. The dashed and dotted lines indicate the
    mean and median displacement, and the circle marks the maximum displacement at sleeper~41.}
    \label{fig:final_sleeper_disp_vib}
\end{figure}
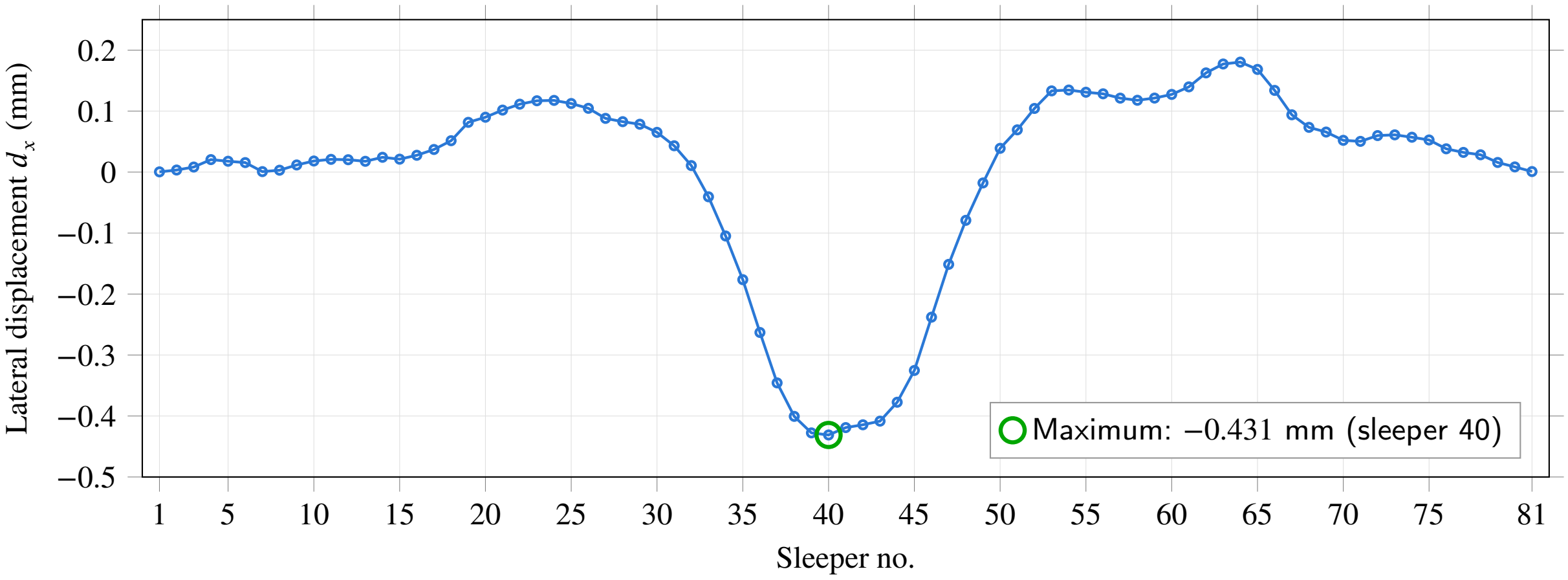
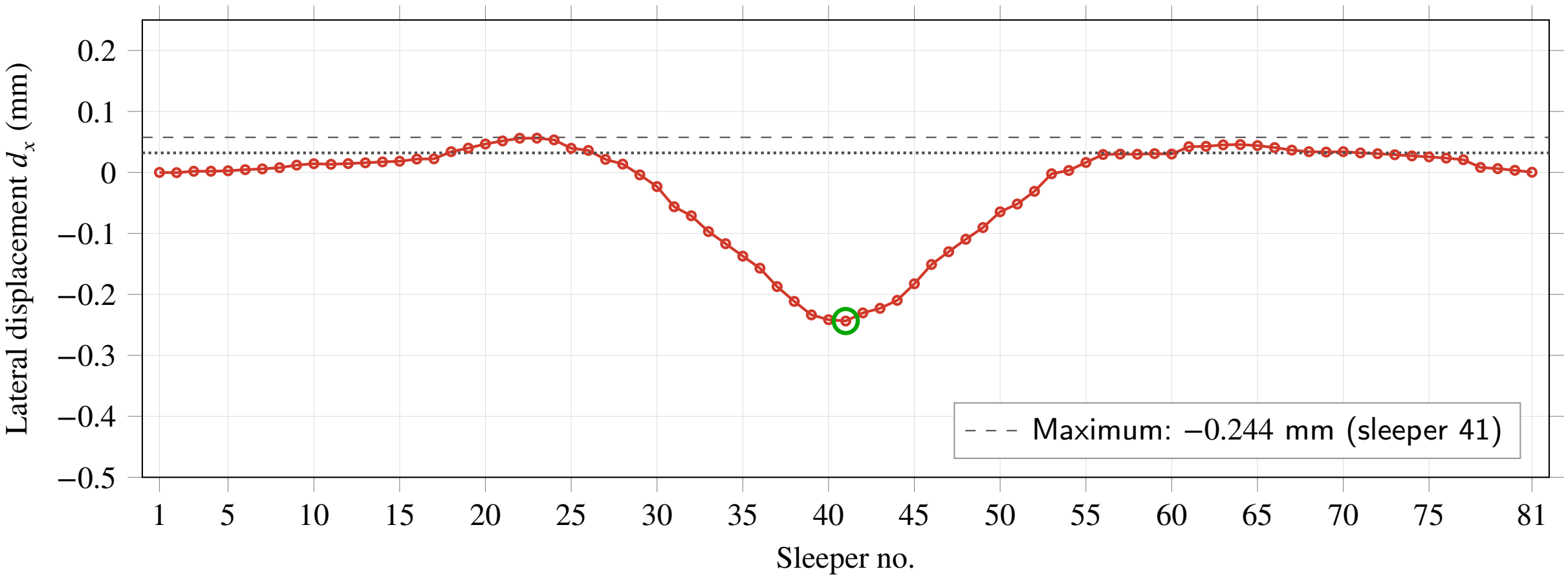
\begin{figure}[htbp]
    \centering
\definecolor{dxline}{HTML}{D1392B}
\begin{tikzpicture}
  \begin{axis}[
      width=0.97\linewidth,
      height=0.38\linewidth,
      font=\rmfamily,
      xlabel={Sleeper no.},
      ylabel={Lateral displacement $d_x$ (mm)},
      xmin=0, xmax=82,
      ymin=-0.5, ymax=0.25,
      xtick={1,5,10,15,20,25,30,35,40,45,50,55,60,65,70,75,81},
      ytick={-0.5,-0.4,-0.3,-0.2,-0.1,0,0.1,0.2},
      yticklabel style={/pgf/number format/fixed, /pgf/number format/precision=1},
      enlargelimits=false,
      grid=major,
      grid style={gray!25, very thin},
      tick align=outside,
      legend style={draw=black!40, font=\small, at={(0.98,0.04)}, anchor=south east},
      legend cell align=left,
    ]
    \addplot[color=dxline, mark=o, mark size=1.2pt, thick, forget plot] coordinates {
      (1,0.0000)
      (2,-0.0004)
      (3,0.0019)
      (4,0.0020)
      (5,0.0027)
      (6,0.0045)
      (7,0.0058)
      (8,0.0078)
      (9,0.0120)
      (10,0.0143)
      (11,0.0134)
      (12,0.0145)
      (13,0.0158)
      (14,0.0173)
      (15,0.0183)
      (16,0.0219)
      (17,0.0223)
      (18,0.0340)
      (19,0.0399)
      (20,0.0466)
      (21,0.0516)
      (22,0.0561)
      (23,0.0562)
      (24,0.0534)
      (25,0.0396)
      (26,0.0361)
      (27,0.0214)
      (28,0.0137)
      (29,-0.0040)
      (30,-0.0232)
      (31,-0.0563)
      (32,-0.0711)
      (33,-0.0970)
      (34,-0.1169)
      (35,-0.1373)
      (36,-0.1571)
      (37,-0.1872)
      (38,-0.2115)
      (39,-0.2336)
      (40,-0.2415)
      (41,-0.2437)
      (42,-0.2304)
      (43,-0.2229)
      (44,-0.2098)
      (45,-0.1826)
      (46,-0.1510)
      (47,-0.1300)
      (48,-0.1096)
      (49,-0.0904)
      (50,-0.0646)
      (51,-0.0518)
      (52,-0.0310)
      (53,-0.0022)
      (54,0.0032)
      (55,0.0163)
      (56,0.0294)
      (57,0.0300)
      (58,0.0298)
      (59,0.0308)
      (60,0.0301)
      (61,0.0422)
      (62,0.0428)
      (63,0.0452)
      (64,0.0457)
      (65,0.0440)
      (66,0.0407)
      (67,0.0366)
      (68,0.0340)
      (69,0.0334)
      (70,0.0340)
      (71,0.0320)
      (72,0.0307)
      (73,0.0290)
      (74,0.0271)
      (75,0.0255)
      (76,0.0235)
      (77,0.0208)
      (78,0.0082)
      (79,0.0062)
      (80,0.0035)
      (81,0.0003)
    };
    \addplot[black!70, dashed, thin, domain=0:82, samples=2] {0.0575};
    \addplot[black!70, densely dotted, thick, domain=0:82, samples=2] {0.0320};
    \addplot[only marks, mark=o, mark size=3.5pt, green!65!black, very thick] coordinates {(41,-0.2437)};
    \addlegendentry{Maximum: $-0.244$~mm (sleeper 41)}
  \end{axis}
\end{tikzpicture}
    \caption{Lateral displacement $d_x$ of the sleepers along the bridge after one train passage under combined
    rail compression (200~kN) and without vertical base vibration at 4.5~Hz. The dashed and dotted lines indicate the
    mean and median displacement, and the circle marks the maximum displacement at sleeper~41.}
    \label{fig:final_sleeper_disp_novib}
\end{figure}
Figure~\ref{fig:final_sleeper_disp_vib} shows the lateral sleeper
displacement $d_x$ after one train passage under combined thermal rail compression and vertical 
base vibration at 4.5~Hz, sampled at the same phase of each vibration cycle. The displacement is measured keeping the
misaligned position of the track as initial position. The one train passage takes approximately 5.78~s, corresponding to 26 vibration cycles.

The largest displacement occurs in the central zone between sleepers~32 and~49, which
corresponds to the section of the imposed misalignment (Eq.~\eqref{eq:misalignment},
Figure~\ref{fig:misalignment_schematic}). All sleepers in this zone move in the $-x$
direction, and the displacement increases towards the middle of the bridge, reaching
approximately $-0.43$~mm at sleepers~40 at the end of the passage ($t=5.78$~s). In the adjacent transition
zones, the sleepers move in the opposite ($+x$) direction. In the left transition zone
(sleepers~16--31), the displacement reaches approximately $0.11$~mm at sleepers~22--24,
whereas in the right transition zone (sleepers~50--67) it reaches approximately $0.18$~mm. In the end zones (sleepers~1--15
and~72--81), the sleepers remain practically undisplaced, since the rails are clamped at
both ends and the base excitation decreases towards the abutments. Averaged over all 81 sleepers, the
mean and median absolute displacement are $0.11$~mm and $0.07$~mm, respectively.

Without base vibration (Figure~\ref{fig:final_sleeper_disp_novib}), the displacement profile has
the same overall form, but a smaller amplitude. The section moving in the $-x$ direction extends
over sleepers~29--53, with a maximum of $-0.24$~mm at sleeper~41, while in the transition zones the displacement reaches
only $0.06$~mm at sleeper~23 and $0.05$~mm at sleeper~64. Outside the misaligned section, the
sleepers therefore remain practically at rest, with displacements below $0.06$~mm in the
transition zones and below $0.03$~mm in the end zones. This contrasts with the vibrated case, in
which the transition zones move by up to $0.18$~mm. The mean and median absolute
displacement are $0.057$~mm and $0.031$~mm, respectively.

A comparison of the two cases shows that the misaligned sleepers move in the $-x$ direction in both cases, 
with the base vibration increasing the maximum displacement from $-0.24$~mm to $-0.43$~mm. 
The principal difference is evident in the adjacent zones. 
In the absence of vibration, these sleepers remain almost at rest, 
with displacements of only about $0.05$~mm.  With vibration, they move clearly in the
opposite ($+x$) direction, reaching $0.11$~mm at sleeper~23 and $0.18$~mm at sleeper~64,
which is two to four times the value without vibration. The base vibration thus mobilizes
the ballast beyond the misaligned section and spreads the lateral movement into the
neighboring track.
\begin{figure}[htbp]
    \centering
	\input{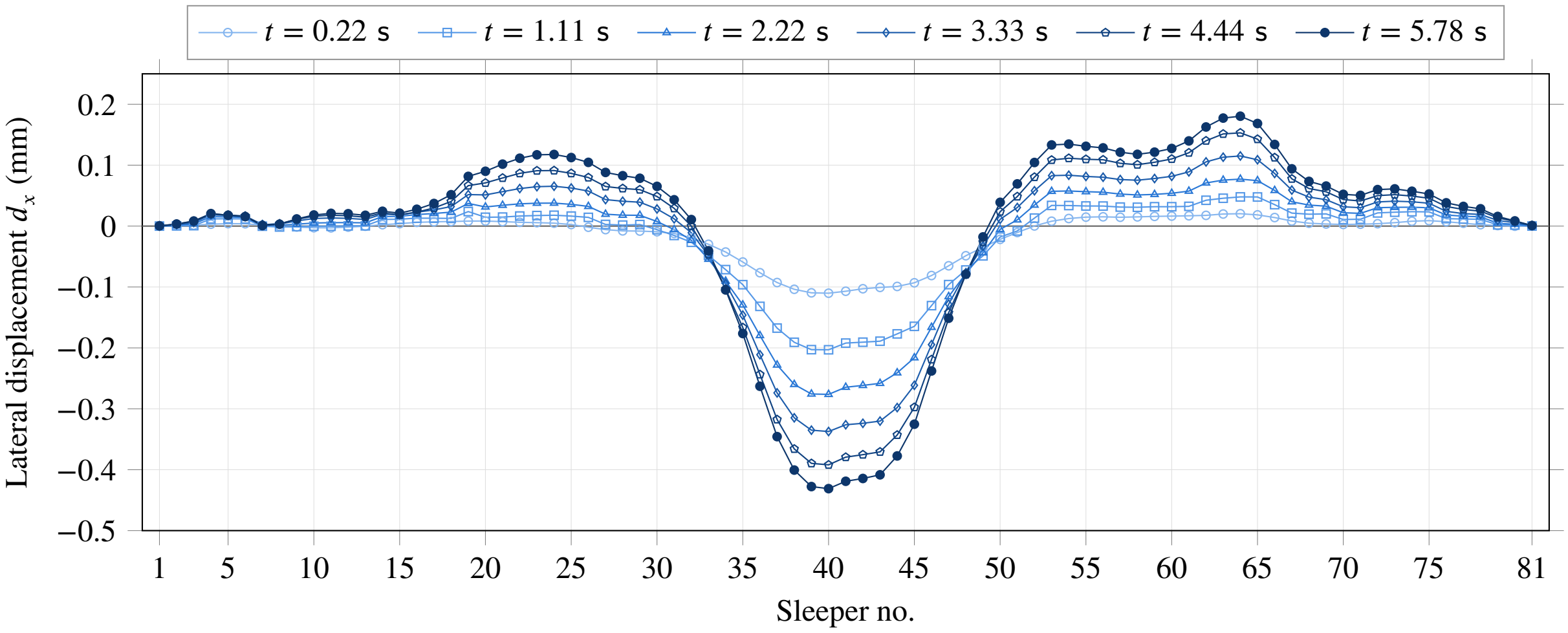}
    \caption{Evolution of the lateral sleeper displacement $d_x$ during one train passage under combined rail
    compression and vertical base vibration at 4.5~Hz, shown at selected times.}
    \label{fig:cycle_vibration_plot}
\end{figure}
\begin{figure}[htbp]
    \centering
	\input{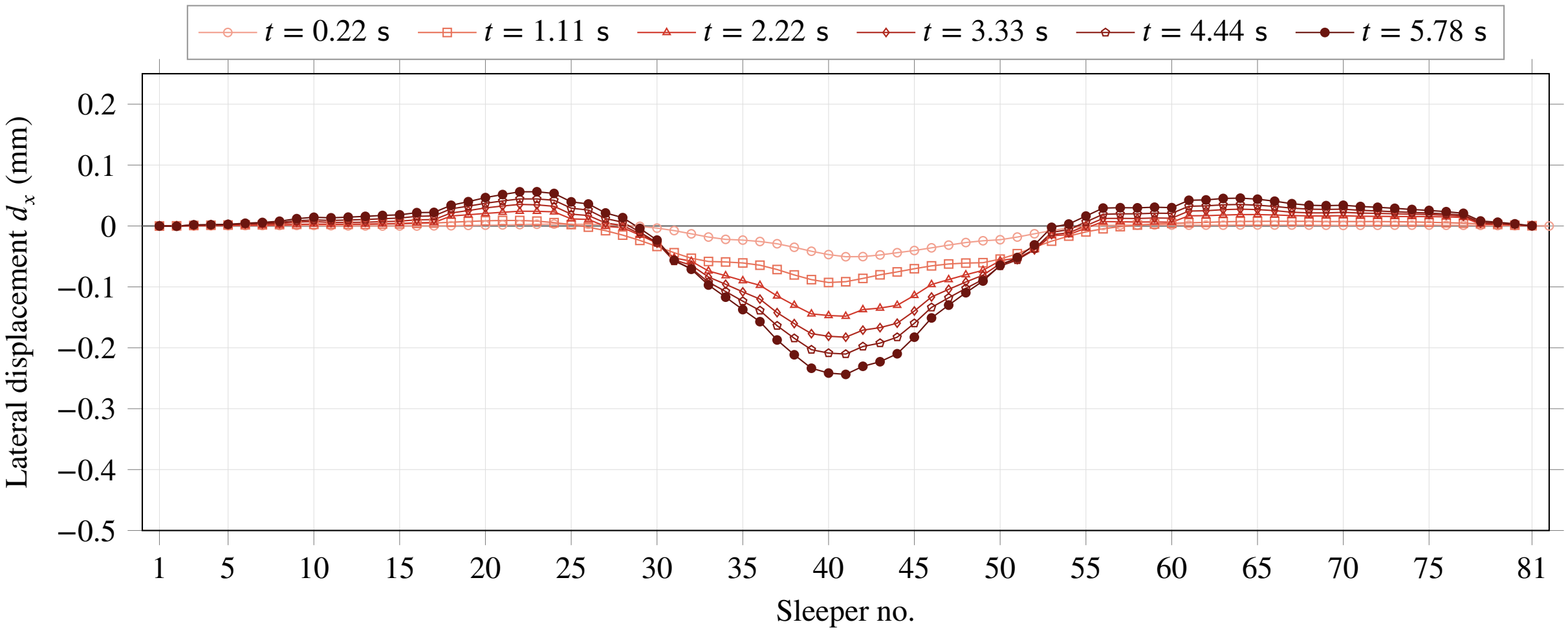}
    \caption{Evolution of the lateral sleeper displacement $d_x$ during one train passage under rail
    compression alone (no vertical base vibration), shown at selected times.}
    \label{fig:cycle_static_plot}
\end{figure}

To examine how sleeper displacement develops during one train passage, the
sleeper-wise lateral displacement is sampled at the same phase of the vibration at selected
times, as shown in Figure~\ref{fig:cycle_vibration_plot}. The most displaced sleeper moves by
$0.07$~mm in the first $0.22$~s, after which the increment decreases to $0.04$~mm in the next
$0.22$~s and to about $0.02$~mm by $t=1.11$~s. During the remainder of the passage, the
displacement grows by about $0.012$~mm per $0.22$~s on average and reaches $-0.43$~mm at
sleeper~40 at $t=5.78$~s. The $+x$ displacement in the adjacent zones grow steadily throughout the
passage, from about $0.01$~mm at $t=0.22$~s to $0.11$~mm and $0.18$~mm. This reduction in the
increment suggests that the lateral resistance of the ballast bed increases during the
passage, as the particles beneath and around the sleeper rearrange and densify under
repeated loading.
\begin{figure*}[htbp]
	\centering
	\includegraphics[width=\textwidth]{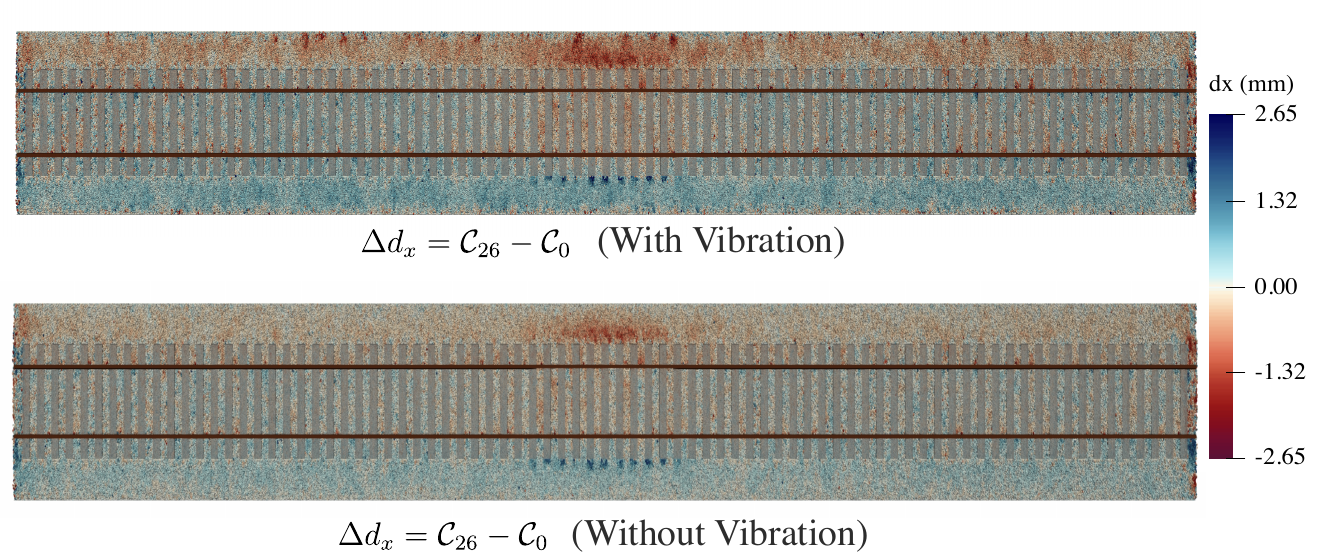}
	\caption{Particle displacement of the ballast bed after one train passage at 4.5 Hz vibration frequency.}
	\label{fig:final_particle_disp}
\end{figure*}
For without vertical base vibration, the sleeper displacement evolves differently, as shown in Figure~\ref{fig:cycle_static_plot}.
The displacement increment is smaller, indicating that the ballast bed retains a higher lateral resistance in the absence of vibration.
Without base vibration (Figure~\ref{fig:cycle_static_plot}), the displacement profile develops
in the same form, but more slowly. The most displaced sleeper moves by $0.05$~mm in the first
$0.22$~s, after which the increment drops quickly to $0.02$~mm in the next $0.22$~s and to
below $0.005$~mm by $t=1.11$~s. During the remainder of the passage, the displacement grows by
about $0.007$~mm per $0.22$~s on average and reaches $-0.24$~mm at sleeper~41 at $t=5.78$~s.
The $+x$ displacement in the adjacent zones develop only gradually and remain below
$0.06$~mm throughout the passage.

\begin{figure*}
    \centering
    \begin{tikzpicture}
        \node[anchor=south west, inner sep=0] (img)
            {\includegraphics[width=.9\textwidth]{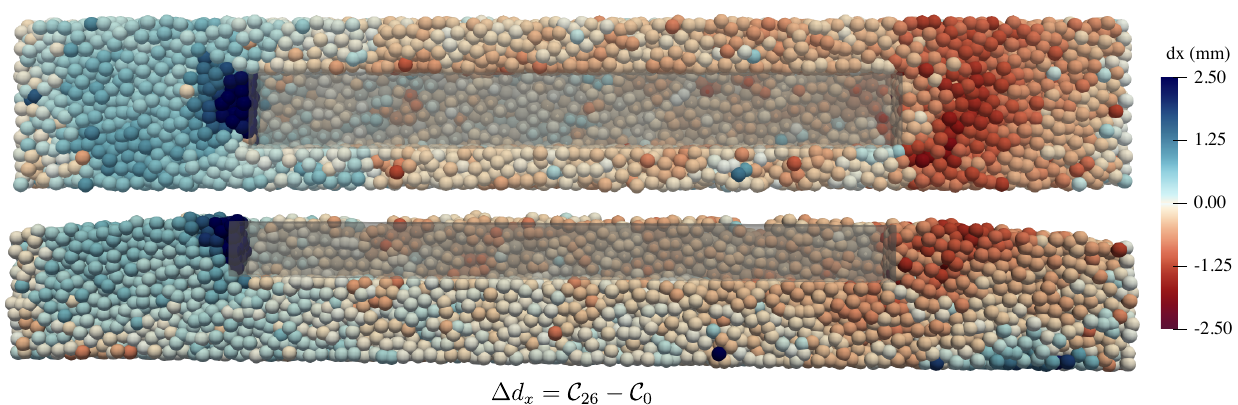}};
        \begin{scope}[x={(img.south east)}, y={(img.north west)},
                      >={Stealth[length=4pt]}, line width=0.6pt, font=\footnotesize]
            \draw[->] (0.001,0.48) -- ++(0.04,0) node[right] {$x$};
            \draw[->] (0.001,0.48) -- ++(0,0.12) node[above] {$z$};
            \draw[->] (0.0,0.07) -- ++(0.04,0) node[right] {$x$};
            \draw[->] (0.0,0.07) -- ++(0,0.12) node[above] {$y$};
        \end{scope}
    \end{tikzpicture}
   	\caption{Cumulative lateral displacement $\Delta d_x = \mathcal{C}_{26}-\mathcal{C}_0$ of the
	ballast particles around sleeper~65 after one train passage under rail compression and
	4.5~Hz vibration: side view (top) and top view (bottom). Positive values denote
	displacement in the $+x$ direction; the sleeper is shown transparent.}
	\label{fig:timestep_particle_disp_sleeper}
\end{figure*}

In both cases, the displacement increment is largest at the beginning of the passage and
decreases with time, but the base vibration sustains it at a higher level. In the first
$0.22$~s, the most displaced sleeper moves by $0.07$~mm with vibration and $0.05$~mm without.
By $t=1.11$~s, the increment without vibration drops to $0.004$~mm, whereas with vibration it
remains at about $0.02$~mm, so that at this time the maximum displacement is already twice as
large ($-0.18$~mm versus $-0.09$~mm). From then on, the displacement grows by about
$0.012$~mm per $0.22$~s with vibration and $0.007$~mm without, and the ratio remains at
about~1.8. In
the adjacent zones, the difference becomes larger with time: with vibration, the right lobe
reaches $0.075$~mm after $2.22$~s, already exceeding the final value of $0.046$~mm without
vibration. In neither case has the displacement converged by the end of the passage.
\paragraph{Particle-scale analysis}
To understand the mechanism of lateral displacement of the sleepers, we also analyze the particle scale behavior of the ballast bed for 
coupled lateral and vertical vibrations. We analyze the particle displacement field for one train passage to gain insights into the underlying deformation mechanisms.
Figure~\ref{fig:final_particle_disp} shows the spatial distribution of the lateral particle 
displacement in the ballast bed. The particle displacement is higher in the central zones, where the sleeper displacement is maximum. In the absence of vibration, the mean and median 
particle displacement magnitudes are 0.57 mm and 0.39 mm, respectively. Under vibrational excitation, 
these values decrease to 0.28 mm and 0.23 mm, respectively. The signed mean displacement under vibration 
is 0.028 mm, indicating a relatively small net directional displacement despite the particle movements. 
Figure~\ref{fig:final_particle_disp} illustrates that
the major part of the particle displacement occurs in the central zones beneath the sleepers for both cases. 
But in the shoulder zones, the particle displacement is smaller and more heterogeneous, reflecting the  local rearrangements
, which is more pronounced with vibration, whereas without vibration, the shoulder particles shows relatively limited displacement.
Figure~\ref{fig:timestep_particle_disp_sleeper} shows the cumulative lateral displacement
$\Delta d_x = \mathcal{C}_{26}-\mathcal{C}_0$ of the ballast particles around sleeper~40,
the sleeper with the largest displacement, after one train passage. The ballast is not carried along rigidly with the
sleeper, and the displacement field is dominated by internal rearrangement of the bed.
The two ends of the sleeper respond in opposite ways. At the leading ($-x$) end, the
shoulder particles move in the $+x$ direction, opposite to the sleeper motion. At the
trailing ($+x$) end, the particles move in the $-x$ direction and fill the gap that opens
behind the sleeper. Beneath the central part of the sleeper, the displacement changes
gradually from one sign to the other and is close to zero near the middle. The top view
shows the same pattern in the cribs, and the side view shows that it extends through the
depth of the bed. 

\begin{figure*}
	\centering
	\includegraphics[width=.9\textwidth]{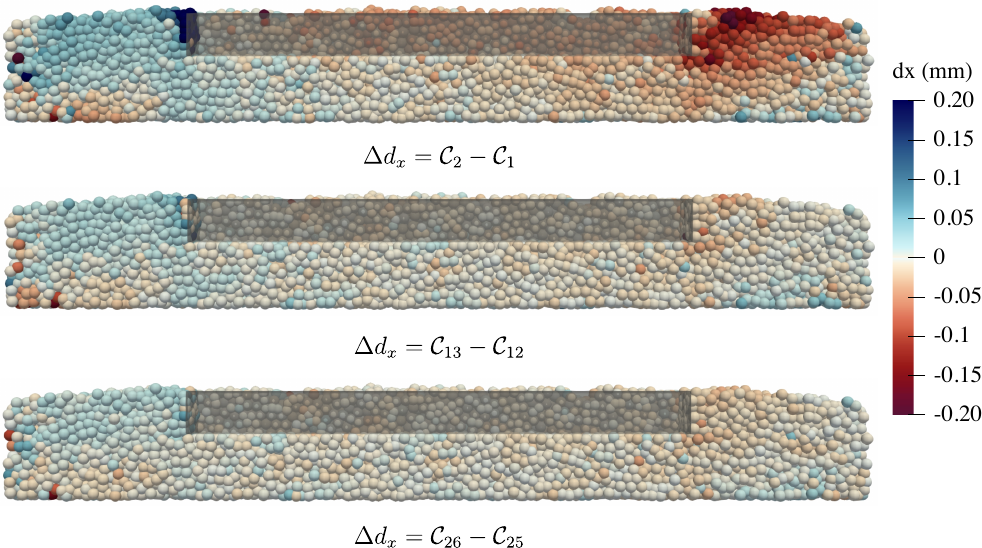}
	\caption{Incremental lateral displacement $\Delta d_x = \mathcal{C}_{n}-\mathcal{C}_{n-1}$ of
	the ballast particles around sleeper~40 over single cycles at the beginning,
	middle and end of one train passage, side view.}
	\label{fig:particle_disp_increment_side}
\end{figure*}

Figure~\ref{fig:particle_disp_increment_side} shows how this field develops over single
vibration cycles. In the first cycle ($\mathcal{C}_2-\mathcal{C}_1$), the increments
already show the pattern of the cumulative field and reach about $\pm0.2$~mm in the
shoulders at both ends of the sleeper, about three times the sleeper increment of
$0.07$~mm in the same period. By the middle of the passage ($\mathcal{C}_{13}-\mathcal{C}_{12}$),
the increments have dropped to a few hundredths of a millimetre, and only a weak trace of
the pattern remains at the leading end. At the end of the passage ($\mathcal{C}_{26}-\mathcal{C}_{25}$),
the increments are close to zero almost everywhere, and only isolated particles at the
free surface still move noticeably. The bed therefore rearranges mainly during the early
cycles and then stabilizes progressively as the ballast compacts and its lateral
resistance increases. This matches the decreasing sleeper displacement increment in
Figure~\ref{fig:cycle_vibration_plot}.

\begin{figure*}[t!]
	\centering
	\includegraphics[width=\textwidth]{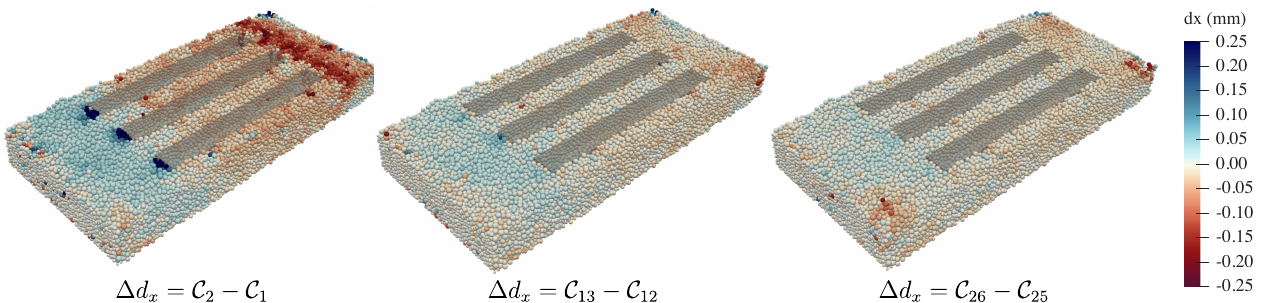}
	\caption{Incremental lateral displacement $\Delta d_x = \mathcal{C}_{n}-\mathcal{C}_{n-1}$ of
	the ballast particles around sleeper~40 over single cycles at the beginning, 
	middle and end of one train passage, isometric view.}
	\label{fig:particle_disp_increment_iso}
\end{figure*}

Figure~\ref{fig:particle_disp_increment_iso} shows the incremental displacement in an isometric view of three adjacent sleepers in the central zone. In the first cycle, all
three sleepers show the same pattern. The ballast at the leading ($-x$) ends moves in the
$+x$ direction, with individual particles at the sleeper ends reaching about $0.25$~mm.
At the trailing ($+x$) ends, the shoulder ballast moves by up to about $-0.2$~mm. The
rearrangement therefore extends along the whole central zone rather than being limited to
a single sleeper. By the middle of the passage, the increments have dropped to a few
hundredths of a millimetre, and by the end they are close to zero, apart from isolated
particles on the shoulder slopes.


\section{Discussion}
The full-scale model captures effects that reduced models cannot represent. Because all
sleepers are coupled through the continuous rails and rest on a shared ballast bed, a local
disturbance is redistributed along the track. This produces displacements well beyond the
misaligned section, which a single-sleeper test bounded by rigid walls cannot reproduce
\citep{guo2020effect,shi2024analysis}. The model also applies the
non-uniform excitation of the bridge deck, so neighboring sleepers and the ballast between
them are excited differently. In contrast to continuum models
\citep{baessler2025ballasted,lim2008parametric}, the lateral resistance is not prescribed but
emerges from the particle interactions. The model can therefore show where the ballast loses
resistance and how this relates to the sleeper movement. 

The results are consistent with the view stated in \autoref{sec:introduction} that bridge
deck vibration reduces the lateral resistance of the ballast \citep{baessler2025ballasted}. Without
vibration, the displacement is concentrated in the misaligned section, where the rail
compression produces the largest lateral force \citep{kish2013track,yang2016thermal}, and the
track outside this section remains practically at rest. The displacement may partly result from the spherical particles, 
which provide less interlocking than
real ballast. With vibration, the adjacent zones are displaced as well, although the lateral
load there is small. This suggests that the vibration reduces the lateral resistance along
the whole track, so that even small lateral loads can displace the sleepers, in agreement with
\citep{kish1985influence,baessler2025ballasted}. Because the rails couple the sleepers, this
effect also spreads into the track adjacent to the misalignment, which single-sleeper tests
cannot capture \citep{guo2020effect,shi2024analysis}.

The misaligned section moves in the $-x$ direction,
while the adjacent zones move in the opposite ($+x$) direction, so that the profile
develops along the track. This redistribution results from the bending stiffness of the
continuous rails, which couple neighboring sleepers. It cannot occur in single-sleeper push
tests, in which the load is applied directly to an isolated sleeper
\citep{guo2020effect,shi2024analysis}. The vibration amplifies the
displacement most strongly in the adjacent zones. There, the lateral load from the rails alone
is too small to mobilize the ballast, and the sleepers remain almost at rest without vibration.
With vibration, they move significantly further, especially in the adjacent zones of the track of the misalignment. The vibration therefore spreads the
lateral movement beyond the misaligned section into the neighboring track.

The particle-scale analysis addresses the second research gap identified in
\autoref{sec:introduction}, namely how the sleeper displacement relates to the ballast motion.
Since the ballast rearranges around the sleeper instead of moving with it, the sleeper
displacement is governed by local rearrangement rather than by a shift of the ballast bed as a
whole. Because the base ballast beneath the middle of the sleeper is hardly
involved, the resistance reduced by the vibration appears to be mainly that of the crib and
shoulder ballast. \citet{shi2024analysis}, in contrast, found that the base ballast
provides most of the static lateral resistance.

The evolution over time suggests that the sleeper
displacement has not converged by the end of the passage. Multiple train passages therefore
need to be simulated to determine whether the displacement reaches a limit or accumulates into
permanent track creep, as reported by \citet{baessler2025ballasted}.

The full-scale model resolves approximately 1.3 million particles, which makes the simulation
computationally expensive. This study is therefore limited to a single train passage. Moreover,
the ballast is represented by spheres with rolling resistance. This reproduces the macroscopic
ballast behavior efficiently, but it cannot fully represent the interlocking of angular ballast
\citep{guo2020discrete,suhr2020simple}. The sleepers are displaced even without vibration, which
may partly result from this lower interlocking. Clumped or polyhedral particles represent the
angularity of ballast more realistically and are expected to provide a higher lateral
resistance \citep{guo2020calibration}. The validation also showed that the model underestimates
the lateral resistance at large numbers of cycles. The absolute displacements are therefore
likely upper estimates, while the trends are expected to hold. In addition, the bridge
excitation is represented by rigid plates, the rail compression is constant, and vertical
wheel loads are not applied. In addition, the bridge
excitation is represented by 81 rigid plates, the rail compression is constant, vertical
wheel loads are not applied, and only one passage is simulated.
\section{Lessons learned}
This study serves a setup for the full-scale \ac{DEM} modeling of a ballasted bridge track and for the
analysis of the ballast behavior at bridge scale. The modeling
started from a single-sleeper setup, which was validated against a vibrating-table experiment. In this validation, the
friction coefficients proved to be the most influential parameters. Spherical particles with rolling resistance, used to
approximate the interlocking of angular ballast, reproduced the measured displacement trend but deviated at larger
numbers of cycles.

The validated model was then extended to a full bridge span by increasing the number of sleepers to 81 and the ballast
bed to approximately 1.3 million particles, with the ballast bed generated around the sleepers to obtain a level and
well-compacted sleeper--ballast interface. To couple the sleepers along the span, the rails were represented as rigid
segments connected by co-rotational beam bonds, which were verified against the Euler--Bernoulli cantilever before being
coupled to the ballast. The coupling through the rails proved essential, since it spreads a local disturbance over many
sleepers, which a single-sleeper setup cannot capture.

Since real tracks always contain small
geometric imperfections, a ballast model should be able to hold a misaligned track in place
under moderate rail compression. In the present setup, the track outside the misaligned
section remains practically at rest, which shows that the ballast provides sufficient lateral
resistance where the lateral load is small. In the misaligned section, however, the sleepers
are displaced even without vibration, which indicates that the spherical particles may not fully
sustain the lateral load induced by the misalignment. This is likely caused by the lower
interlocking of spheres compared with angular ballast \citep{guo2020discrete,suhr2020simple}.
Particle shapes that better represent the angularity of ballast, such as clumps or polyhedra
\citep{guo2020calibration}, may improve the lateral resistance and provide a more realistic simulation of the ballast behavior.

Furthermore, the present excitation varies only in space, with a constant amplitude and
frequency throughout the passage. On a real bridge, the deck vibration also varies with time, 
it builds up as the train enters, may be amplified by resonance, and decays after the train has
left. Future simulations should therefore apply time-dependent excitation.


    

\section{Conclusion}
This study presented a GPU-accelerated full-scale \ac{DEM} multibody model of a ballasted bridge track
to investigate sleeper and ballast response under bridge vibration and thermally induced lateral loading. 
The model resolves the complete bridge ballast bed with 81 sleepers and approximately 1.3 million particles, 
and was first validated against vibrating-table experiments. The validation showed good overall agreement, 
with an mean absolute percentage error below 10\%, confirming that the adopted modeling approach captures the essential 
lateral displacement behavior of the rail track system.

At bridge scale, the continuous rails couple the sleepers. The misaligned section therefore
moves in the $-x$ direction, while the adjacent zones move in the opposite direction. Without
vibration, the displacement is concentrated in the misaligned section, and the track outside
this section remains mostly at rest. With the vibration in this study, the maximum displacement increases
from $0.24$ to $0.43$~mm, and the adjacent zones are displaced two to four times more than
without vibration. The vibration therefore reduces the lateral resistance along the whole
track and spreads the lateral movement beyond the misaligned section.

At the particle scale, the ballast does not move with the sleepers but rearranges around the
sleeper ends, while the ballast beneath the middle of the sleepers remains almost at rest.
The vibration thus mainly enhances local rearrangement rather than
shifting the ballast as a whole. This rearrangement is largest in the first cycles and
decreases as the bed compacts.

The conclusions should be interpreted within the modeling assumptions that ballast grains were modeled as spheres with
rolling resistance, which supports interlocking between the spherical particles. However, this representation cannot fully capture the 
complex interlocking behavior of real ballast aggregates and provide sufficient lateral resistance to the sleepers.
This suggests that a spherical-ballast representation cannot provide the full resistance mechanism of real ballast under
combined loading, especially when local rearrangement controls the response.

The excitation varies only in space and not in time, the rail
compression is constant, vertical wheel loads are not applied, and only one passage is
simulated because of the computational cost. Future work should therefore 
apply time-dependent excitation, and simulate multiple passages to
determine whether the displacement converges or accumulates into permanent track creep.
Moreover, using clump-based or other complex particle shapes in future can improve the simulation because they can better represent ballast angularity, multi-point
contacts, and dilation-driven interlocking that controls lateral resistance and local force chains in transition zones.




\clearpage 






\printcredits

 \bibliographystyle{elsarticle-num-names}
\bibliography{cas-refs}



\end{document}